\documentclass[reprint,nofootinbib,amsmath,amssymb,aps,prd,floatfix]{revtex4-2}

\usepackage{bm}
\usepackage{booktabs}
\usepackage{dsfont}

\usepackage{tikz}
\usetikzlibrary{arrows.meta}

\usepackage{physics}
\usepackage{graphicx}

\usepackage{hyperref}
\usepackage{mathtools}

\usepackage[dvipsnames]{xcolor}

\newcommand{\avg}[1]{\langle #1\rangle}
\newcommand{\Real}{\operatorname{Re}}
\newcommand{\id}{\mathds{1}}
\newcommand{\TT}{\mathrm{TT}}
\newcommand{\intk}{\int\!\frac{\dd^3k}{(2\pi)^3}}
\newcommand{\intkk}{\int\!\frac{\dd^3 k \, \dd^3 k'}{(2\pi)^6}}
\newcommand{\ddI}{\widetilde{\ddot{I}}}
\newcommand{\tg}{t_{\mathrm{g}}}
\newcommand{\tP}{t_{\mathrm{P}}}
\newcommand{\curr}{\mathcal{I}}
\newcommand{\evec}[1]{\mathbf{e}_{#1}}
\newcommand{\Bloop}{\mathbf{B}_{\mathrm{loop}}}

\numberwithin{equation}{section}

\makeatletter
\renewcommand*{\thesection}{\arabic{section}}
\renewcommand*{\thesubsection}{\thesection.\arabic{subsection}}
\renewcommand*{\p@subsection}{}
\renewcommand*{\thesubsubsection}{\thesubsection.\arabic{subsubsection}}
\renewcommand*{\p@subsubsection}{}

\makeatother

\begin{document}
\title{Gravity as a side channel in quantum key distribution}
\author{Moustafa Ismail}
\email{MoustafaKamel.Ismail@unh.edu}
\author{David Mattingly}
\email{David.Mattingly@unh.edu}
\affiliation{University of New Hampshire, Durham, New Hampshire 03824, USA}
\date{\today}

\begin{abstract}
Security proofs for quantum key distribution usually assume that an eavesdropper, Eve, knows nothing about the basis or the bit chosen by the sender, Alice. Yet quantum state preparation is inherently a physical process that generically emits electromagnetic and gravitational radiation. The electromagnetic part can be screened passively by a (super)conductor; only information about the total charge leaks out, and it cannot carry a qubit, as superselection rules forbid superpositions of different charges. Gravity differs on both counts: there is no negative mass, hence no gravitational conductor for passive screening, and its Poincar\'e charges---energy, momentum, and angular momentum---are not superselected and can therefore carry qubits. Gravitational leakage is thus a side channel that Alice cannot passively shield. Using the BB84 protocol as a testing ground, we ask how much Eve can learn about Alice's bit solely from gravitational leakage, without ever directly intercepting Alice's signal. We work this out for a simple, concrete preparation and determine how the leak scales with the size of Alice's control apparatus and the duration of her control pulse. For this toy model, Eve can guess the bit with an advantage of order $\tP/\tg$, where $\tP$ is the Planck time and $\tg$ the duration of the control pulse---negligible in practice, but nonzero in principle.
\end{abstract}
\maketitle

\section{Introduction}
In modern society, secure communication has become of utmost importance. Financial transactions, government communications, sensitive corporate data transfers, and even private conversations all rely on the security of communication channels. Yet, we have little control over these channels; an adversary can intercept a message in transit, copy it, tamper with its content, or even impersonate the intended receiver. One way to secure communication between two parties is via cryptography, whereby the sender encrypts a message so that only the intended receiver can decrypt it.

A common cryptosystem is the public-key, or asymmetric, cryptosystem~\cite{DiffieHellman1976,RSA1978}. Here, the receiver, Bob, keeps a \emph{private key} safe and uses it to generate a \emph{public key} that anyone may see. The sender, Alice, encrypts her message with the public key, and only Bob's private key can decrypt it. An eavesdropper, Eve, can read the message in transit but cannot decrypt it without that private key. The security of a public-key cryptosystem therefore comes down to how difficult it is to obtain the private key from the public key. It relies on computational complexity, e.g., on the presumed difficulty of factoring large integers~\cite{RSA1978}. Such hardness assumptions are often unproven and can technically fail~\cite{VolzConger2026}; indeed, a sufficiently powerful quantum computer can factor large integers in polynomial time~\cite{Shor1997}, which is why post-quantum cryptography standards are being developed.

Alternatively, Alice and Bob may use the same key for both encryption and decryption. This is the private-key, or symmetric, cryptosystem. Here, Alice chooses a private key, uses it to encrypt a message, and sends the encrypted message to Bob. On receiving Alice's message, Bob uses the same key to decrypt it. This communication is provably secure provided that the private key is truly random and at least as long as the message itself~\cite{Shannon1949}. The key must also be used only once (hence the name one-time pad~\cite{Vernam1926}); otherwise, Eve may recognize patterns across successive uses. Security then hinges on the secrecy of the key, whence a question naturally arises: \emph{how can Alice and Bob securely share the key in the first place?} This is the problem of key distribution.

The security of classical key distribution usually relies on computational complexity. Two parties may use a public-key cryptosystem to distribute a key and then use that key in a private-key cryptosystem for the communication itself. The problem therefore persists, albeit in a different form---the whole scheme still rests on computational complexity, which is not a sufficiently reassuring foundation.

While quantum mechanics poses a threat to classical key distribution, it also provides a secure alternative. Quantum key distribution (QKD) allows Alice and Bob to establish a secret key by sending quantum states over a possibly insecure channel~\cite{GisinRMP2002,ScaraniRMP2009,Pirandola2020,Xu2020}. Its security depends not on computational complexity but on the correctness of the fundamental laws of physics. The idea is to exploit the fact that measuring a quantum system generally disturbs it. If Eve extracts information from the quantum states in transit, she necessarily disturbs them and thereby risks revealing her presence. We illustrate this idea in Sec.~\ref{sec:bb84} with the BB84\footnote{The protocol is named after its inventors, Bennett and Brassard, and the year of publication, 1984.} protocol~\cite{BB84}.

It has been proven that BB84 is secure~\cite{LoChau1999,Mayers2001,ShorPreskill}. However, the proofs usually assume, often implicitly, that Eve has no knowledge of Alice's choice of basis or bit; the best she can do is guess. In practice, of course, information leakage is possible~\cite{GisinTrojan2006,LoCurtyTamaki2014}. The very act of preparing a quantum state in a particular basis is a physical process, so it can leave unintended imprints in degrees of freedom other than the signal. Electromagnetic leakage, for example, is a side channel that Eve can exploit---without alerting Alice or Bob---to improve her otherwise uninformed guess~\cite{vanEck1985}. Indeed, source imperfections and unintended emissions have entered security analyses~\cite{KoashiPreskill2003,Gottesman2004,Lucamarini2015,TamakiLeaky2016,WangLeaky2018,Pereira,Xu2020}.

Many such side channels can, at least in principle, be engineered away~\cite{BraunsteinPirandola2012,LoCurtyQi2012}. To avoid electromagnetic leakage, for instance, Alice need only surround her apparatus with a (super)conductor. Its positive and negative electric charges then rearrange themselves until the field outside no longer depends on how the charges and currents inside are arranged~\cite{Jackson}. This is passive screening, in the sense that nothing about the apparatus needs to be known for it to work. What a conductor cannot hide is the total enclosed electric charge, which Gauss's law reveals at any distance. That charge, however, \emph{cannot} carry Alice's bit; her states must be able to form superpositions, and a superselection rule forbids superposing states of different total charge~\cite{WWW1952}. The only electromagnetic record that survives the screening then reveals nothing about the bit.

Gravity is different in this regard. While electric charges come in both signs and can therefore cancel one another's field, there is no negative mass with which to screen the gravitational field, and hence no gravitational counterpart of a conductor. Gravity couples universally to energy and momentum, so any preparation process that moves energy and momentum around leaves a gravitational imprint or memory~\cite{1985ZhETF..89..744B,Strominger:2014pwa}. To be sure, masses can be arranged \emph{by design} to cancel \emph{some} of the multipole moments of that imprint. In fact, at first order in Newton's constant, the gravitational field can in principle be arranged so that measurements outside a region reveal nothing about its interior except---in analogy with Gauss's law and the total electric charge---its total Poincar\'e charges, i.e., its energy, momentum, and angular momentum~\cite{DonnellyGiddings2018,Giddings2019}. But, we emphasize, such an arrangement is a matter of design. Beyond perturbation theory, the long-range constraints of gravity render the very notion of localized information subtle~\cite{DonnellyGiddings2016a,DonnellyGiddings2016,DonnellyGiddings2017}, and even this partial hiding is not expected to survive in a fully nonlinear, holographic setting~\cite{DonnellyGiddings2017,Marolf2009,Laddha2021,Raju2022,Giddings2022}.

Even in the ideal case where everything is hidden but the Poincar\'e charges, gravity still differs from electromagnetism, because the Poincar\'e charges are not superselected like electric charges. Superpositions of different angular momenta, for example, are routine; the state $\ket{+}$ of a spin is one. Thus, unlike in electromagnetism, what cannot be hidden \emph{can} reveal the bit.

The idea that gravity may threaten QKD has been explored before. In one proposed attack on BB84, Eve intercepts the qubit, correlates it with the position of a macroscopic test mass, and reads off the resulting gravitational field~\cite{Plaga2006}. Whether such an attack succeeds, however, hinges on the unknown dynamics of quantum gravity, and so it was argued that the security of BB84 rests on more than the known laws of physics. More recently, a message was sent through a brick wall by moving a mass on one side and detecting its field with a gravimeter on the other, a direct experimental confirmation that a gravitational signal cannot be passively blocked~\cite{Groszek2026}. Our setting differs from both of these. First, our calculation needs nothing beyond quantum mechanics and linearized gravity, so the lack of a complete quantum theory of gravity, which is central to the argument of Ref.~\cite{Plaga2006}, plays no role here. Moreover, Eve never intercepts the signal itself, so her presence leaves no trace in the error statistics. Second, in contrast with Ref.~\cite{Groszek2026}, the gravitational leak is not a message Alice wishes to send; it is instead an unwanted by-product of preparing her qubit.

In this paper, we ask how much Eve can learn \emph{solely from the gravitational radiation}. We address the question in a deliberately simple, concrete setting. Alice's qubit is a spin at the center of a circular current loop, and she rotates it with a pulse of the loop's magnetic field. The spin's own dipole field pushes back on the current in the wire, so the loop tilts, absorbing the angular momentum given up by the spin. As the loop recoils, it emits gravitational radiation. We quantize this radiation and ask how well Eve can tell Alice's two bit values apart solely from it, once the basis has been announced. We find that the bit-dependent part of the radiation contains $N \sim (\tP/\tg)^2$ gravitons, where $\tP$ is the Planck time and $\tg$ is the duration of the pulse; the size of the loop, its mass, and its current all drop out. Eve then guesses the bit with an advantage of $\sqrt{N}$ over a random guess. Moreover, the quantum fluctuations of the spin leave this advantage intact at leading order.

The paper is organized as follows. In Sec.~\ref{sec:bb84}, we give a brief review of the ideal BB84 protocol and of what a record of Alice's preparation can reveal to Eve without her intercepting the signal. In Sec.~\ref{sec:setup}, we present Alice's setup. In Sec.~\ref{sec:classical}, we derive the gravitational waves that the recoil emits. In Sec.~\ref{sec:quantum}, we quantize these waves, count the gravitons, find how well Eve can guess the bit, and show that the fluctuations of the spin do not change the answer at leading order. In Sec.~\ref{sec:screening}, as an extended aside, we discuss how active designs can screen certain multipoles, with pedagogical examples for a classical bit and a qubit, together with the holographic perspective that complete screening is impossible but decoding may be exponentially complex. In Sec.~\ref{sec:conclusion}, we conclude, discussing what depends on the details of our example and what is more general.

\subsection*{Notation and conventions}
\label{sec:notation}

We work in natural units, $\hbar=c=1$. For electromagnetism, we use Heaviside--Lorentz units, $\epsilon_0=\mu_0=1$. The Minkowski metric is $\eta_{\mu\nu}=\mathrm{diag}(-1,1,1,1)$. Greek indices run over spacetime and Latin indices over space, and repeated indices are summed. Since the spatial metric is Euclidean, we do not distinguish upper and lower spatial indices, so that, numerically, $A^i=\delta^{ij}A_j=A_i$. The letter $x$ labels Alice's bit, so we label the Cartesian components of vectors and tensors by $1,2,3$ rather than by $x,y,z$. We denote the Cartesian unit vectors by $\evec{x}$, $\evec{y}$, $\evec{z}$ and the Pauli matrices by $\sigma_x$, $\sigma_y$, $\sigma_z$. Bold symbols denote spatial vectors, hats denote operators, overdots denote time derivatives, and tildes denote Fourier transforms.

\section{The BB84 protocol}
\label{sec:bb84}

Before addressing what gravity may reveal to Eve, we first give a brief account of the ideal BB84 protocol, which allows Alice and Bob to establish a secret key by sending qubits over an insecure quantum channel and communicating over an authenticated, but otherwise public, classical channel.

\subsection{Signals and sifting}

The BB84 protocol uses the $Z$ basis, $\{\ket{0},\ket{1}\}$, and the complementary $X$ basis, $\{\ket{+},\ket{-}\}$, which are the eigenbases of the Pauli matrices $\sigma_z$ and $\sigma_x$, respectively,
\begin{align}
 \sigma_z\ket{0} = +\ket{0},\qquad \sigma_z\ket{1} = -\ket{1},\qquad \sigma_x\ket{\pm} = \pm\ket{\pm}.
\end{align}
The two bases are related by
\begin{align}
    \ket{\pm} = \frac{\ket{0}\pm\ket{1}}{\sqrt{2}}.
\end{align}

Alice chooses a random preparation basis $a\in\{Z,X\}$ together with a random classical bit $x \in \{0,1\}$. The four possible states of her qubit, $\ket{\psi_{ax}}$, are therefore
\begin{align}\label{eq:signals}
    \ket{\psi_{Z0}} &= \ket{0},
    &
    \ket{\psi_{Z1}} &= \ket{1},
    \\
    \ket{\psi_{X0}} &= \ket{+},
    &
    \ket{\psi_{X1}} &= \ket{-}.
\end{align}
They are not all mutually orthogonal; states from different bases overlap, with $|\!\braket{\psi_{Zx}}{\psi_{Xx'}}\!|^2=1/2$ for all $x,x'\in\{0,1\}$. Measuring a qubit in transit can then give one of two kinds of result. If the measurement is made in the basis Alice used to prepare the qubit, the bit is identified with certainty. If, on the other hand, it is made in the complementary basis, either outcome occurs with probability $1/2$.

The procedure goes as follows. In each round, Alice sends Bob the state $\ket{\psi_{ax}}$. Bob independently chooses a measurement basis $b$ and obtains an outcome $y$. If Eve does not tamper with the signal, he finds $y=x$ whenever $b=a$, and either outcome with probability $1/2$ otherwise. Alice and Bob then publicly announce their bases, but not their bits. They discard the rounds in which they chose different bases and keep the rest. Their \emph{sifted keys} are then two identical bit strings, made of Alice's bits from the rounds with $b=a$. When all the choices are random, about half of the rounds survive sifting.

Let us now take Eve's point of view. In ideal BB84, Eve has access only to the qubit in transit. Because she knows nothing about Alice's bit, she must average over it, so the density operator available to her is
\begin{align}
    \rho_{\mathrm{signal}} = \frac{1}{2} \sum_{x=0}^1 \ket{\psi_{ax}}\!\bra{\psi_{ax}} = \frac{\id}{2}, \qquad a \in\{Z,X\}.
\end{align}
Since $\rho_{\mathrm{signal}}$ is independent of $a$, every measurement by Eve yields the same statistics in either case. She therefore cannot learn the basis from the signal alone, and any attempt to extract the bit without knowing the basis necessarily leaves a trace in the error statistics.

\subsection{Error tests}
\label{sec:error_tests}

To quantify errors, Alice and Bob compare a randomly selected subset of their sifted bits. The corresponding quantum bit error rate, which we denote by $Q_a$, is the probability that their bit values disagree, conditioned on Bob having used Alice's basis $a$:
\begin{align}
    Q_a \equiv \Pr(y\neq x\,|\,b=a).
\end{align}

To see how such a test detects Eve's presence, suppose that Eve intercepts a qubit, measures it in a basis of her choosing, and sends Bob a fresh qubit prepared according to her outcome. Half of the time, she happens to choose Alice's basis; she then learns the bit and introduces no error. The other half, she measures in the complementary basis, obtains a random outcome, and sends Bob a state that disagrees with Alice's bit in half of the rounds that survive sifting. On average, then, she introduces an error rate of $Q_a=1/4$, which Alice and Bob would surely notice. More elaborate attacks do much better, but the trade-off is always there: any information that Eve extracts from the qubit in transit comes at the cost of a disturbance~\cite{BB84,GisinRMP2002,ScaraniRMP2009}, and if the disturbance is too large, Alice and Bob simply abort and start over.

What we are after in this work is an altogether different kind of information gain. We seek a gravitational effect that correlates Alice's preparation, her basis or her bit, with a subsystem accessible to Eve. In that case, to gain information, Eve does not need to intercept the signal at all, so Alice and Bob never learn of her presence.

\subsection{Preparation records}
\label{sec:preparation_records}

In an attack of the kind outlined above, Eve starts out in a state independent of the signal and becomes correlated with it only during transmission. The physical process by which Alice prepares the signal, however, can leave a record that depends on her basis and bit \emph{before} the qubit ever leaves her laboratory. That record can reveal information even when the intended signal reaches Bob without errors; hence no error test can detect it.

For concreteness, let $\rho_g^{ax}$ be the state of the outgoing radiative modes of the gravitational field when Alice prepares the bit $x$ in the basis $a$, with the signal and the rest of her laboratory traced out. When Eve does not know the bit, she must average over it, so she has
\begin{align}
 \rho_g^a \equiv \frac{1}{2}\sum_{x=0}^1\rho_g^{ax}.
 \label{eq:conditional_states}
\end{align}

Eve can make use of these records once Alice and Bob have announced their bases. She then knows the basis $a$ of every round that survives sifting, and her task is to tell $\rho_g^{a0}$ from $\rho_g^{a1}$, i.e., to guess the bit given the radiation.\footnote{Before the announcement, Eve could instead try to tell $\rho_g^{Z}$ from $\rho_g^{X}$, learn the basis, and use it to measure the signal in transit. Averaging over the bit leaves only the radiation common to the two bit values, so in the arrangement of Sec.~\ref{sec:setup} this basis leak is far larger than the bit leak we compute, although it is still tiny for any laboratory source. Exploiting it, however, requires Eve to intercept the signal. Since her guess of the basis would be barely better than random, she would introduce errors and reveal herself. We do not consider such attacks here; our Eve never intercepts the signal and remains undetected.} To guess the bit, she must discriminate between two equally likely density operators, $\rho_1$ and $\rho_2$. Her best guessing probability is given by the Holevo--Helstrom formula~\cite{Watrous},
\begin{align}\label{eq:helstrom}
 P_{\mathrm{guess}} =\frac{1+D}{2},
\end{align}
where $D$ is the trace distance,
\begin{align}
 D \equiv \frac{1}{2}\|\rho_1-\rho_2\|_1,
\end{align}
and
\begin{align}
    \|M\|_1 \equiv \Tr\sqrt{M^\dagger M}
\end{align}
is the trace norm of an operator $M$. For a Hermitian $M$, the trace norm is the sum of the absolute values of its eigenvalues. If $D=0$, Eve's measurement is no better than a random guess; if $D=1$, she can distinguish the two states perfectly.

\section{A spin rotated by a current loop}
\label{sec:setup}

We now set up Alice's laboratory. A real apparatus, with its current supply, return paths, mechanical supports, and so on, is of course complicated, and we make no attempt to model all of it here. Instead, we would like a very simple arrangement in which Alice's bit is carried by a Poincar\'e charge, and in which we can follow where that charge goes as she prepares her qubit. The arrangement below is simple enough to be worked out analytically.

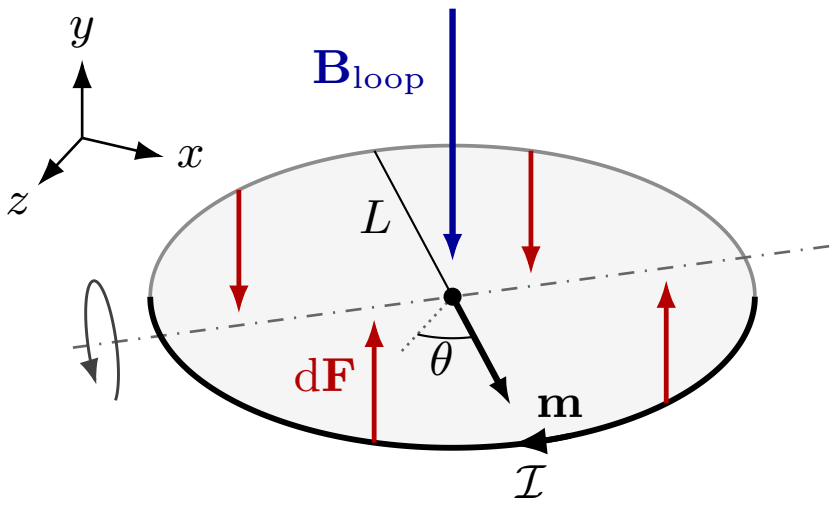
\begin{figure}[tb]
\centering
\begin{tikzpicture}[
    x={(0.906cm,-0.211cm)}, y={(0cm,0.866cm)}, z={(-0.423cm,-0.453cm)},
    >={Latex[length=1.9mm,width=1.3mm]},
    font=\small,
    force/.style={->, line width=0.9pt, red!70!black}]
  \def\R{2.0}
  \def\th{40}
  \def\F{0.95}
  \fill[black!4] plot[domain=0:360, samples=120, smooth cycle] ({\R*cos(\x)}, 0, {\R*sin(\x)});
  \draw[line width=0.7pt, black!45]
    plot[domain=155:335, samples=90, smooth] ({\R*cos(\x)}, 0, {\R*sin(\x)});
  \foreach \p in {200,260}
    \draw[force] ({\R*cos(\p)},0,{\R*sin(\p)}) -- ++(0,{-\F},0);
  \draw[black!60, dash dot, line width=0.5pt]
    ({-1.3*\R*cos(\th)},0,{1.3*\R*sin(\th)}) -- ({1.3*\R*cos(\th)},0,{-1.3*\R*sin(\th)});
  \begin{scope}[shift={({-1.2*\R*cos(\th)},0,{1.2*\R*sin(\th)})}]
    \draw[-{Latex[length=1.7mm,width=1.3mm]}, line width=0.55pt, black!75] plot[domain=-35:250, samples=50]
      ({0.42*cos(\x)*sin(\th)}, {0.42*sin(\x)}, {0.42*cos(\x)*cos(\th)});
  \end{scope}
  \draw[line width=0.4pt] (0,0,0) -- ({\R*cos(180+90-\th)},0,{\R*sin(180+90-\th)})
    node[pos=0.55, left=0pt] {$L$};
  \draw[black!60, densely dotted, line width=0.5pt] (0,0,0) -- (0,0,0.8);
  \draw[line width=0.4pt] plot[domain=0:\th, samples=25] ({0.55*sin(\x)}, 0, {0.55*cos(\x)});
  \node at ({0.82*sin(\th/2)}, 0, {0.82*cos(\th/2)}) {$\theta$};
  \draw[->, line width=1.2pt, blue!60!black] (0,2.2,0) -- (0,0.26,0)
    node[pos=0.25, left=1pt] {$\mathbf{B}_{\mathrm{loop}}$};
  \draw[->, line width=1.2pt] (0,0,0) -- ({1.5*sin(\th)},0,{1.5*cos(\th)})
    node[right=1pt] {$\mathbf{m}$};
  \fill (0,0,0) circle (1.7pt);
  \draw[line width=1.1pt]
    plot[domain=-25:155, samples=90, smooth] ({\R*cos(\x)}, 0, {\R*sin(\x)});
  \draw[line width=1.1pt, -{Latex[length=2.4mm,width=1.8mm]}]
    plot[domain=42:54, samples=6] ({\R*cos(\x)}, 0, {\R*sin(\x)});
  \node[below=1pt] at ({\R*cos(50)}, 0, {\R*sin(50)}) {$\mathcal{I}$};
  \foreach \p in {20,80}
    \draw[force] ({\R*cos(\p)},0,{\R*sin(\p)}) -- ++(0,{\F},0);
  \node[red!70!black, left=0pt] at ({\R*cos(80)}, {0.55*\F}, {\R*sin(80)}) {$\mathrm{d}\mathbf{F}$};
  \begin{scope}[shift={(-2.45cm,1.05cm)}, ->, line width=0.5pt]
    \draw (0,0,0) -- (0.6,0,0) node[right=-1pt] {$x$};
    \draw (0,0,0) -- (0,0.6,0) node[above=-1pt] {$y$};
    \draw (0,0,0) -- (0,0,0.7) node[below left=-2pt] {$z$};
  \end{scope}
\end{tikzpicture}
\caption{Alice's laboratory. A spin (dot) sits at the center of a thin circular loop of wire of radius $L$ in the $xz$-plane. A pulse of current $\mathcal{I}(t)$ produces the field $\mathbf{B}_{\mathrm{loop}}$ along $-y$ at the spin and rotates its moment $\mathbf{m}$ in the $xz$-plane, away from the $z$-axis (dotted) by the angle $\theta$. The dipole field of the spin pushes each piece of wire along $\pm y$ (red arrows), with a strength proportional to $\mathbf{e}_r\cdot\mathbf{m}$, where $\mathbf{e}_r$ is the unit vector from the spin to the piece. The forces add up to zero, but their torque, equal and opposite to the one on the spin, tilts the loop about the dash-dotted axis $\mathbf{m}\times\mathbf{e}_y$, along which they vanish; the curved arrow shows the sense of the tilt.}
\label{fig:setup}
\end{figure}

Consider a spin-$\tfrac{1}{2}$ at the origin. Its magnetic moment and spin angular momentum operators are
\begin{align}\label{eq:magnetic_moment}
    \hat{\mathbf{m}} =m_0\boldsymbol{\sigma},\qquad \hat{\mathbf{S}}=\frac{\boldsymbol{\sigma}}{2},
\end{align}
where $\boldsymbol{\sigma} \equiv (\sigma_x,\sigma_y,\sigma_z)$ is the Pauli vector and $m_0$ is the magnitude of the moment. In either basis, $Z$ or $X$, the two bit values carry opposite angular momenta, $\pm1/2$ along the $z$-axis or the $x$-axis. In the $xz$-plane lies a thin circular loop of wire of radius $L$, centered on the spin (Fig.~\ref{fig:setup}). A current $\curr(t)$ in the loop produces at its center the magnetic field
\begin{align}
 \Bloop(t)=-B(t)\,\evec{y},\qquad B=\frac{\curr}{2L}.
 \label{eq:applied_field}
\end{align}
By the symmetry of the loop, this field has no gradient at the center, so the spin feels a torque but no net force.

\subsection{A rotation that prepares the BB84 states}
\label{sec:rotation}

The Hamiltonian of the spin is given by the magnetic coupling $-\hat{\mathbf{m}}\cdot\Bloop$, so, by Eqs.~\eqref{eq:magnetic_moment} and~\eqref{eq:applied_field},
\begin{align}
 \hat{H}_{\mathrm{spin}}(t)=m_0B(t)\,\sigma_y \equiv \frac{\dot{\theta}(t)}{2}\,\sigma_y,
\label{eq:spin_hamiltonian}
\end{align}
where
\begin{align}
 \theta(t)\equiv 2m_0\int_{-\infty}^t B(t')\,\dd t'
 \label{eq:theta}
\end{align}
is the angle through which the spin has rotated by the time $t$. The strength of the magnetic field sets the rate of rotation, $\dot{\theta}=2m_0B$.

Since the field always points along the same axis, the Hamiltonians at different times commute, and the time-evolution operator is simply the exponential of the integrated Hamiltonian---no time ordering is needed. Expanding the exponential and using $\sigma_y^2=\id$ to collect the even and odd powers, we find
\begin{align}
 \hat{U}(t) = e^{-i\theta(t)\sigma_y/2} =\cos\left(\frac{\theta}{2}\right)\id-i\sin\left(\frac{\theta}{2}\right)\sigma_y,
 \label{eq:spin_evolution}
\end{align}
which rotates the spin about the $y$-axis through the angle $\theta(t)$. If $\theta_\infty\equiv\theta(t\to\infty)$ is the final angle, then for $\theta_\infty=\pi/2$,
\begin{align}
 \hat{U}\ket{0}=\ket{+},\qquad \hat{U}\ket{1}=-\ket{-}.
\end{align}
Thus, up to an irrelevant overall phase, a $\pi/2$ rotation about the $y$-axis maps the two $Z$-basis states onto the two $X$-basis states.

We take this to be how Alice physically prepares her $X$-basis states. We assume that she is handed a spin in $\ket{0}$ or $\ket{1}$. If she chooses the $Z$ basis, she does not switch on her magnetic field. If instead she chooses the $X$ basis, she switches the field on once, with $\theta_\infty=\pi/2$. The pulse is the same for both bit values, so whatever the loop does on its own during the pulse---the energy of its field, the magnetic pressure of its current on its own wire, the work of its power supply---is common to the two bit values. Only the spin, together with what responds to it in the loop, depends on the bit.

During the rotation, the mean moment $\mathbf{m}\equiv\avg{\hat{\mathbf{m}}}$ and the mean angular momentum $\mathbf{S}\equiv\avg{\hat{\mathbf{S}}}$ rotate together,
\begin{align}
 \mathbf{m}^{(x)}(t) &=(-1)^x m_0\bigl(\sin\theta(t),0,\cos\theta(t)\bigr),
 \label{eq:moment}\\
 \mathbf{S}^{(x)}(t) &=\frac{(-1)^x}{2}\bigl(\sin\theta(t),0,\cos\theta(t)\bigr),
 \label{eq:spin_mean}
\end{align}
where $x\in\{0,1\}$ is the bit that Alice prepares. (We will drop the label $x$ whenever the bit does not matter.) Both start along $\pm\evec{z}$ and rotate in the $xz$-plane through the angle $\theta(t)$, always perpendicular to the applied field. The dipole field of the spin therefore has no component along $\evec{y}$ anywhere in the plane of the loop, so it threads no flux through the loop, induces no voltage in it, and leaves its current undisturbed.

In what follows, we replace the magnetic moment operator by its mean value, as if the spin were a classical source. Of course, a single spin is far from classical, and its fluctuations are certainly not small; in the state $\ket{+}$, for instance, $\avg{\sigma_y}=0$, yet the variance, $\avg{\sigma_y^2}-\avg{\sigma_y}^2=1$, is as large as it can be. But we return to these fluctuations in Sec.~\ref{sec:mixed}.

\subsection{The recoil of the loop}
\label{sec:recoil}

The applied field exerts a torque $\mathbf{m}\times\Bloop$ on the spin, so, by the rotational form of Newton's second law, the angular momentum of the spin changes at the rate\footnote{This can also be checked directly from Eqs.~\eqref{eq:applied_field}, \eqref{eq:moment}, and~\eqref{eq:spin_mean}, with $\dot{\theta}=2m_0B$.}
\begin{align}
 \dot{\mathbf{S}}=\mathbf{m}\times\Bloop.
 \label{eq:spin_torque}
\end{align}
Because angular momentum is conserved, the loop, as it rotates the spin, must itself absorb the angular momentum that the spin gives up.

The mechanism by which this happens can be seen directly as follows. At a distance $r$ from the spin, along the unit vector $\mathbf{e}_r\equiv\mathbf{r}/r$, the dipole field of the spin is\footnote{This is the near-zone, or quasistatic, field. It is valid as long as the moment changes slowly compared with the time light takes to cross the loop, $L\ll\tg$; the retarded corrections, which involve $\dot{\mathbf{m}}$ and $\ddot{\mathbf{m}}$, are suppressed by powers of $L/\tg$~\cite{Jackson}.}
\begin{align}
 \mathbf{B}_{\mathrm{dip}}(t,\mathbf{r})
 \simeq\frac{3\mathbf{e}_r\bigl(\mathbf{e}_r\cdot\mathbf{m}(t)\bigr)-\mathbf{m}(t)}
 {4\pi r^3}.
 \label{eq:dipole_field}
\end{align}
A point on the loop is at $\mathbf{r} = L\mathbf{e}_r$, where the unit vector $\mathbf{e}_r=(\cos\varphi,0,\sin\varphi)$ now lies in the $xz$-plane. Let the current flow along the tangent unit vector $\mathbf{e}_\varphi\equiv(-\sin\varphi,0,\cos\varphi)$, which is the direction that produces the field of Eq.~\eqref{eq:applied_field}. Since $\mathbf{e}_r$ and $\mathbf{m}$ both lie in the $xz$-plane, it is easy to see that
\begin{align}
 \mathbf{e}_\varphi\times\mathbf{e}_r=\evec{y},\qquad
 \mathbf{e}_\varphi\times\mathbf{m}=(\mathbf{e}_r\cdot\mathbf{m})\,\evec{y}.
\end{align}
The force on a piece of wire of length $\dd l=L\,\dd\varphi$ is then
\begin{align}
 \dd\mathbf{F}=\curr\,\dd l\;\mathbf{e}_\varphi\times\mathbf{B}_{\mathrm{dip}}
 =\frac{B\,(\mathbf{e}_r\cdot\mathbf{m})}{\pi L}\,\dd\varphi\;\evec{y}.
 \label{eq:wire_force}
\end{align}
Each piece of the wire is thus pushed out of the plane of the loop, with a strength proportional to $\mathbf{e}_r\cdot\mathbf{m}$. Pieces on the side toward which the moment points are pushed one way, and pieces on the opposite side the other way (Fig.~\ref{fig:setup}). These forces add up to zero, so the loop as a whole is not pushed anywhere. They do, however, exert a torque. Using $\mathbf{e}_r\times\evec{y}=\mathbf{e}_\varphi$ and $\oint\mathbf{e}_\varphi\,(\mathbf{e}_r\cdot\mathbf{m})\,\dd\varphi=\pi\,\mathbf{m}\times\evec{y}$, we find that the torque on the loop is
\begin{align}
 \oint L\mathbf{e}_r\times\dd\mathbf{F}
 =B\,\mathbf{m}\times\evec{y}=-\mathbf{m}\times\Bloop=-\dot{\mathbf{S}},
 \label{eq:loop_torque}
\end{align}
indeed equal and opposite to the torque on the spin. The angular momentum that the spin gives up thus goes into the loop. Once the pulse is over, the loop is left tilting slowly, carrying the angular momentum $-\Delta\mathbf{S}$, where $\Delta\mathbf{S}$ is the net change in the mean angular momentum of the spin.

We shall see in Sec.~\ref{sec:classical} that what radiates is the second time derivative of the quadrupole moment of the energy density. For the loop, whose energy is almost all in the rest mass of its wire, this is the second moment of its mass distribution,
\begin{align}
 M^{\mathrm{loop}}_{ij}\equiv\oint\lambda\,\dd l\;x_ix_j,
\end{align}
where $\lambda$ is the mass of the wire per unit length and $\mathbf{x}$ is the position of the piece $\dd l$. Each piece starts at rest and moves with a tiny speed $v \ll 1$, so that $\dot{M}^{\mathrm{loop}}_{ij}=\oint\lambda\,\dd l\,(x_iv_j+x_jv_i)$. Differentiating once more and using Newton's second law, $\dd\mathbf{F} = \lambda\,\dd l\;\dot{\mathbf{v}}$, we find
\begin{align}
 \ddot{M}^{\mathrm{loop}}_{ij}=\oint\bigl(x_i\,\dd F_j+x_j\,\dd F_i\bigr)+2\oint\lambda\,\dd l\;v_iv_j.
\end{align}
The last term is quadratic in $v$, and so we drop it. Inserting Eq.~\eqref{eq:wire_force} into the first term and using the identity $\oint (\mathbf{e}_r)_i(\mathbf{e}_r\cdot\mathbf{m})\,\dd\varphi=\pi m_i$, we find
\begin{align}
 \ddot{M}^{\mathrm{loop}}_{ij}=B\,\bigl[m_i(\evec{y})_j+m_j(\evec{y})_i\bigr].
\end{align}
Its trace, $\ddot{M}^{\mathrm{loop}}_{ii} =2B\,\mathbf{m}\cdot\evec{y}$, vanishes, so this is also the second time derivative of the trace-free quadrupole, $I^{\mathrm{loop}}_{ij}\equiv M^{\mathrm{loop}}_{ij}-\frac{1}{3}\delta_{ij}M^{\mathrm{loop}}_{kk}$. Finally, Eq.~\eqref{eq:spin_torque} gives us $\dot{\mathbf{S}}\times\evec{y}=B\,\mathbf{m}$, and hence
\begin{align}
 \ddot{I}^{\mathrm{loop}}_{ij}=(\dot{\mathbf{S}}\times\evec{y})_i\,(\evec{y})_j+(\dot{\mathbf{S}}\times\evec{y})_j\,(\evec{y})_i.
 \label{eq:loop_quadrupole}
\end{align}

Notice that the mass of the loop, its radius, and its current have all dropped out. Since $\dot{\mathbf{S}}\times\evec{y}=(-\dot{S}_3,0,\dot{S}_1)$, the only nonzero components are
\begin{align}
 \ddot{I}^{\mathrm{loop}}_{12}=\ddot{I}^{\mathrm{loop}}_{21}=-\dot{S}_3,\qquad
 \ddot{I}^{\mathrm{loop}}_{23}=\ddot{I}^{\mathrm{loop}}_{32}=\dot{S}_1.
 \label{eq:loop_components}
\end{align}
Integrated over the pulse, Eq.~\eqref{eq:loop_quadrupole} gives the net change in $\dot{I}^{\mathrm{loop}}_{ij}$,
\begin{align}
 \Delta\dot{I}^{\mathrm{loop}}_{ij}
 =(\Delta\mathbf{S}\times\evec{y})_i\,(\evec{y})_j+(\Delta\mathbf{S}\times\evec{y})_j\,(\evec{y})_i,
 \label{eq:kick}
\end{align}
which is nonzero because the loop is left tilting once the pulse is over. We shall see in Sec.~\ref{sec:counting} that this net change determines the strength of the radiation at low frequencies.

\section{Gravitational waves sourced by Alice}
\label{sec:classical}

As parts of Alice's apparatus move, or as the fields that control her qubit are switched on and off, gravitational waves are emitted. Let us take a closer look at how this occurs and what the classical output looks like, before applying the result to the recoiling loop. For our purposes, we need only work with linearized gravity.

\subsection{The source and its outgoing field}

We start from the Einstein field equations,
\begin{align}\label{EinsteinFieldEquations}
 G_{\mu\nu} = 8\pi G T_{\mu\nu},
\end{align}
where $G_{\mu\nu}$ is the Einstein tensor and $T_{\mu\nu}$ is the total stress--energy tensor. By ``total'' we mean that it includes everything that gravitates---the qubit, the apparatus, the control fields, and so on. Here, $T^{00}$ is the energy density, $T^{0i}$ is the momentum density, and $T^{ij}$ is the spatial stress tensor.

Equation~\eqref{EinsteinFieldEquations} is a set of complicated, highly nonlinear, coupled partial differential equations for the metric tensor $g_{\mu\nu}$. Fortunately, we need only the weak-field limit. When spacetime is \emph{almost} flat, we may write
\begin{align}
g_{\mu\nu}=\eta_{\mu\nu} +h_{\mu\nu},\qquad
 |h_{\mu\nu}|\ll1,
\label{eq:gravity_metric_split}
\end{align}
where $\eta_{\mu\nu}$ is the Minkowski metric, $h_{\mu\nu}$ is a tiny, dimensionless perturbation, and indices are raised and lowered with $\eta_{\mu\nu}$. As is standard, we introduce the trace-reversed perturbation,
\begin{align}
 \bar{h}_{\mu\nu} \equiv h_{\mu\nu}-\frac{1}{2}\eta_{\mu\nu}h,
 \qquad h \equiv \eta^{\mu\nu}h_{\mu\nu}.
 \label{eq:trace_reverse}
\end{align}
Under an infinitesimal coordinate transformation $x^\mu\mapsto x^\mu+\xi^\mu$, the perturbation changes as $h_{\mu\nu} \mapsto h_{\mu\nu}-\partial_\mu\xi_\nu-\partial_\nu\xi_\mu$, so that $\partial^\mu\bar{h}_{\mu\nu} \mapsto \partial^\mu\bar{h}_{\mu\nu}-\Box\xi_\nu$. One can therefore always choose $\xi_\nu$ such that $\Box\xi_\nu=\partial^\mu\bar{h}_{\mu\nu}$, and the transformed field obeys the Lorenz gauge condition, $\partial^\mu\bar{h}_{\mu\nu}=0$. In this gauge, the linearized Einstein tensor reduces to $G_{\mu\nu}=-\frac{1}{2}\Box\bar{h}_{\mu\nu}$, and Eq.~\eqref{EinsteinFieldEquations} becomes a set of sourced wave equations~\cite{FlanaganHughes,Tong},
\begin{align}
 \Box\bar{h}_{\mu\nu}=-16\pi G T_{\mu\nu},\qquad
 \partial^\mu\bar{h}_{\mu\nu}=0.
 \label{eq:lorenz_wave}
\end{align}
Taking the divergence of the wave equation and using the gauge condition, we find that the total stress--energy tensor must be locally conserved,
\begin{align}
 \partial^\mu T_{\mu\nu}=0.
\label{eq:conservation}
\end{align}

Not all ten components of $\bar{h}_{\mu\nu}$ are physical degrees of freedom, however, and not all of the physical ones propagate. Gauge freedom and the constraint equations leave \emph{only two} freely propagating degrees of freedom, captured by the transverse-traceless (TT) spatial field $h_{ij}^{\TT}$, for which
\begin{align}
 \partial_i h_{ij}^{\TT}=0,\qquad
 \delta_{ij}h_{ij}^{\TT}=0.
\end{align}
The scalar and vector parts of the perturbation are constrained by the source rather than freely propagating; the interested reader may refer to Ref.~\cite{FlanaganHughes} for the full gauge-invariant decomposition.

To find the gravitational wave generated by Alice's apparatus, we impose retarded boundary conditions, which exclude any incoming radiation. The solution to Eq.~\eqref{eq:lorenz_wave} is then
\begin{align}
 \bar{h}_{\mu\nu}(t,\mathbf{x})
 =4G\int\dd^3x'\,
 \frac{T_{\mu\nu}(t-|\mathbf{x}-\mathbf{x}'|,\mathbf{x}')}
 {|\mathbf{x}-\mathbf{x}'|},
 \label{eq:retarded}
\end{align}
where, as causality dictates, each source element is evaluated at the retarded time. To extract the radiative modes from it, we define
\begin{align}
 \Pi_{ij}(\mathbf{n})& \equiv \delta_{ij}-n_i n_j,\\
 \Lambda_{ij,kl}(\mathbf{n})
 &\equiv \frac{1}{2}(\Pi_{ik}\Pi_{jl}+\Pi_{il}\Pi_{jk}-\Pi_{ij}\Pi_{kl}),
 \label{eq:TT_projector}
\end{align}
where $\mathbf{n}$ is a unit vector along the direction of propagation. Contracted with a vector, the projector $\Pi_{ij}(\mathbf{n})$ removes the vector's $\mathbf{n}$ component. The first two terms of $\Lambda_{ij,kl}(\mathbf{n})$ do the same for both indices of a symmetric tensor; the last term removes the trace in the transverse plane.

Now, let the source have size $R_{\mathrm{src}}$, and let the observer be in the radiation zone, at a distance $r \gg R_{\mathrm{src}}$. Expanding $|r\mathbf{n}-\mathbf{x}'|=r-\mathbf{n}\cdot\mathbf{x}'+ \mathcal{O}(R_{\mathrm{src}}^2/r)$ in the retarded solution and keeping only the leading $1/r$ term in the denominator, we obtain the so-called far-zone formula
\begin{align}
 h_{ij}^{\TT}(t,r\mathbf{n})
 =\frac{4G}{r}\Lambda_{ij,kl}(\mathbf{n})
 \int\dd^3x'\,T^{kl}(u+\mathbf{n}\cdot\mathbf{x}',\mathbf{x}'),
 \label{eq:far_wave}
\end{align}
where $u=t-r$ is the retarded time.

\subsection{The quadrupole approximation}

In practice, a laboratory gate lasts much longer than the light-crossing time of a typical apparatus. We are therefore justified in assuming that $\omega R_{\mathrm{src}}\ll1$ for all frequencies with appreciable emission. A Taylor expansion around $u$, keeping $\mathbf{x}'$ fixed, gives
\begin{align}
 T^{kl}(u+\mathbf{n}\cdot\mathbf{x}',\mathbf{x}')
 &=T^{kl}(u,\mathbf{x}')\nonumber\\
 &\quad+(\mathbf{n}\cdot\mathbf{x}')\,\dot{T}^{kl}(u,\mathbf{x}')+\cdots.
\label{eq:long_wavelength_expansion}
\end{align}
Each successive term brings another factor of order $\omega R_{\mathrm{src}}$, so, to leading order, the whole source is evaluated at the common retarded time $u$. What we are left with in Eq.~\eqref{eq:far_wave} is thus the integral of the spatial stress,
\begin{align}
 h_{ij}^{\TT}(t,r\mathbf{n})
 = \frac{4G}{r}\Lambda_{ij,kl}(\mathbf{n})
 \int\dd^3x'\,T^{kl}(u,\mathbf{x}').
\label{eq:far_wave_quadrupole}
\end{align}

Local conservation of $T_{\mu\nu}$, Eq.~\eqref{eq:conservation}, allows us to trade this integral for the second moment of the energy density, which is usually much easier to compute. We define the unreduced and the symmetric trace-free quadrupoles,
\begin{align}
 M_{ij}(t) & \equiv \int\dd^3x'\,x'_i x'_j T^{00}(t,\mathbf{x}'),\label{eq:gravity_quadrupole1}\\
 I_{ij}(t) & \equiv M_{ij}(t)-\frac{1}{3}\delta_{ij}M_{kk}(t).
\label{eq:gravity_quadrupole2}
\end{align}
Differentiating Eq.~\eqref{eq:gravity_quadrupole1} with respect to $t$ and using the time component of Eq.~\eqref{eq:conservation}, $\dot{T}^{00}=-\partial_kT^{k0}$, we obtain
\begin{align}
 \dot{M}_{ij}(t)
 &=-\int\dd^3x'\,x'_i x'_j\partial_kT^{k0}(t,\mathbf{x}')\nonumber\\
 &=\int\dd^3x'\,\left(\delta_{ik}x'_j+\delta_{jk}x'_i\right)T^{k0}(t,\mathbf{x}')\nonumber\\
 &=\int\dd^3x'\,\Big(x'_iT^{j0}(t,\mathbf{x}') +x'_jT^{i0}(t,\mathbf{x}')\Big).
\label{eq:gravity_quadrupole_first_derivative}
\end{align}
In the second line, we integrated by parts and dropped boundary terms, since the source is localized. Differentiating once more, this time using the spatial components of Eq.~\eqref{eq:conservation}, $\dot{T}^{i0}=\dot{T}^{0i}=-\partial_kT^{ki}$, and integrating by parts again, we find
\begin{align}
 \ddot{M}_{ij}(t)
 &=-\int\dd^3x'\, \Big(x'_i\partial_kT^{kj}(t,\mathbf{x}') +x'_j\partial_kT^{ki}(t,\mathbf{x}')\Big)\nonumber\\
 &=\int\dd^3x'\, \Big(\delta_{ik}T^{kj}(t,\mathbf{x}') +\delta_{jk}T^{ki}(t,\mathbf{x}')\Big)\nonumber\\
 &=2\int\dd^3x'\,T^{ij}(t,\mathbf{x}'),
 \label{eq:gravity_stress_quadrupole}
\end{align}
where, in the last step, we used the symmetry of $T^{ij}$. Consequently, Eq.~\eqref{eq:far_wave_quadrupole} becomes
\begin{align}
 h_{ij}^{\TT}(t,r\mathbf{n})
 &=\frac{2G}{r}\Lambda_{ij,kl}(\mathbf{n})\ddot{M}_{kl}(u)\nonumber\\
 &=\frac{2G}{r}\Lambda_{ij,kl}(\mathbf{n})\ddot{I}_{kl}(u).
 \label{eq:quadrupole_wave}
\end{align}
The second equality follows because $\Lambda_{ij,kl}(\mathbf{n})$ annihilates pure-trace tensors.

Notice that all we used to get here was the local conservation of the total stress--energy tensor, Eq.~\eqref{eq:conservation}. The quadrupole in Eq.~\eqref{eq:quadrupole_wave} is therefore the second moment of the \emph{total} energy density, including the rest mass of Alice's apparatus as well as the energy of its fields. This is why the recoiling loop of Sec.~\ref{sec:recoil} is a source in its own right.

With the waveform in hand, we next ask how much energy the wave carries. At leading order, the outgoing energy flux of the TT field is
\begin{align}
 \frac{\dd E_g}{\dd t\,\dd\Omega}
 =\frac{r^2}{32\pi G}
 \left\langle\dot{h}_{ij}^{\TT}\dot{h}_{ij}^{\TT}\right\rangle,
 \label{eq:wave_flux}
\end{align}
where the angular brackets denote an average over oscillations when appropriate~\cite{FlanaganHughes,Tong}. Taking one time derivative of Eq.~\eqref{eq:quadrupole_wave} and substituting into Eq.~\eqref{eq:wave_flux}, we obtain
\begin{align}
 \frac{\dd E_g}{\dd t\,\dd\Omega} =\frac{G}{8\pi}
 \left\langle
 (\Lambda_{ij,kl}\dddot{I}_{kl})
 (\Lambda_{ij,mn}\dddot{I}_{mn})\right\rangle.
\label{eq:quadrupole_angular_flux}
\end{align}
To carry out the angular integral, we use the identity
\begin{align}
 \int\dd\Omega\,
 (\Lambda_{ij,kl}W_{kl})(\Lambda_{ij,mn}W_{mn})
 =\frac{8\pi}{5}W_{ij}W_{ij},
 \label{eq:angular_TT}
\end{align}
which is valid for any symmetric trace-free tensor $W_{ij}$ and follows from the angular averages $\int\dd\Omega\,n_in_j=\frac{4\pi}{3}\delta_{ij}$ and $\int\dd\Omega\,n_in_jn_kn_l=\frac{4\pi}{15}(\delta_{ij}\delta_{kl}+\delta_{ik}\delta_{jl}+\delta_{il}\delta_{jk})$. With $W_{ij}=\dddot{I}_{ij}$, the rate of energy emission is therefore
\begin{align}
 \frac{\dd E_g}{\dd t} =\frac{G}{5}
 \left\langle\dddot{I}_{ij}\dddot{I}_{ij}\right\rangle.
 \label{eq:power}
\end{align}
For a complete finite pulse, we no longer need the average, and the total energy is
\begin{align}
 E_g=\frac{G}{5}\int_{-\infty}^{\infty}\dd t\,
 \dddot{I}_{ij}(t)\dddot{I}_{ij}(t).
 \label{eq:pulse_energy}
\end{align}
These are the standard leading-order quadrupole expressions for the energy emitted by the source~\cite{Tong,Carroll}.

\subsection{The waveform of the recoiling loop}
\label{sec:loop_waveform}

We now put the two pieces together. By Eqs.~\eqref{eq:loop_quadrupole} and~\eqref{eq:quadrupole_wave}, the part of Alice's radiation that is sourced by the recoil is
\begin{align}
 h_{ij}^{\TT}(t,r\mathbf{n})=\frac{2G}{r}\Lambda_{ij,kl}(\mathbf{n})\ddot{I}^{\mathrm{loop}}_{kl}(u).
\end{align}
To see what this looks like, consider an observer on the $z$-axis, $\mathbf{n}=\evec{z}$. The projector keeps only the components in the $xy$-plane and removes their trace, so, of the components in Eq.~\eqref{eq:loop_components}, only $\ddot{I}^{\mathrm{loop}}_{12}$ survives. This observer receives a purely cross-polarized wave,
\begin{align}
 h_\times\equiv h^{\TT}_{12}=-\frac{2G}{r}\,\dot{S}_3(t-r).
 \label{eq:h_cross}
\end{align}
An observer on the $x$-axis instead receives $h^{\TT}_{23}=(2G/r)\,\dot{S}_1(t-r)$, whereas one on the symmetry axis of the loop receives nothing. Since $\dot{\mathbf{S}}$ is of order $\hbar/\tg$, this is an amplitude of order $2G\hbar/(c^4r\tg)$ in ordinary units.

Of course, the loop is not the only part of the laboratory whose stress--energy changes with the bit. The magnetic energy shared by the spin and the loop, with density $\Bloop\cdot\mathbf{B}_{\mathrm{dip}}$, is linear in the spin and flips with the bit as well. Unlike the recoil, however, it is an energy that merely comes and goes; it is there only while the pulse is on, and it leaves nothing moving at the end, so its $\dot{I}_{ij}$ suffers no net change. Its size is set by the coupling of the spin to the field, $m_0B\sim1/\tg$, and it is spread over a region of size $L$ around the spin, so its quadrupole is of order $L^2/\tg$. Two time derivatives make its $\ddot{I}_{ij}$ of order $L^2/\tg^3$, smaller than the $1/\tg$ of the recoil by a factor of order $(L/\tg)^2$, or $(L/c\tg)^2$ in ordinary units. The higher multipoles of the recoiling loop, which the quadrupole approximation neglects, are suppressed by the same factor, since the loop is symmetric under inversion through its center and its odd multipoles vanish. We therefore neglect both. Recoiling matter radiates far more than energy that comes and goes, and so we focus on it.

What the loop does on its own, however, is macroscopic, and it radiates far more strongly than the spin does, but it is common to the two bit values. As we shall see next, anything common to the two bit values drops out of Eve's question about the bit.

\section{Gravitons and what Eve learns}
\label{sec:quantum}

Because Eve performs a quantum measurement, we need the quantum state of Alice's outgoing gravitational wave. Fortunately, at weak fields and at frequencies far below the Planck scale, the linearized field can be quantized like any other free field~\cite{TongQFT}, with no need for a full quantum theory of gravity.

\subsection{The radiation state}
\label{sec:coherent}

Expanded to quadratic order in $h_{\mu\nu}$, the Einstein--Hilbert action contains a free TT sector which, with $\kappa\equiv\sqrt{32\pi G}$, is the action of a free massless field $h^{\TT}_{ij}/\kappa$. Like any free field, it is a collection of independent harmonic oscillators, one for each wave vector $\mathbf{k}$ and each of the two polarizations $s$, with frequency $\omega_{\mathbf{k}}=|\mathbf{k}|$. Quantizing them gives the field operator (Appendix~\ref{app:coherent})
\begin{align}
 &\hat{h}^{\TT}_{ij}(t,\mathbf{x})
 =\kappa\sum_s\intk\frac{1}{\sqrt{2\omega_{\mathbf{k}}}}\nonumber\\
 &\times\Bigl[\varepsilon^s_{ij}(\mathbf{k})\hat{a}_s(\mathbf{k})
 e^{-i(\omega_{\mathbf{k}}t-\mathbf{k}\cdot\mathbf{x})} +\varepsilon^{s*}_{ij}(\mathbf{k})\hat{a}_s^\dagger(\mathbf{k})
 e^{i(\omega_{\mathbf{k}}t-\mathbf{k}\cdot\mathbf{x})}\Bigr],
\label{eq:gravity_mode_expansion}
\end{align}
where the TT polarization tensors are normalized as $\varepsilon^{s*}_{ij}\varepsilon^{s'}_{ij}=\delta_{ss'}$, and the annihilation and creation operators $\hat{a}_s(\mathbf{k})$ and $\hat{a}_s^\dagger(\mathbf{k})$ obey
\begin{align}
 [\hat{a}_s(\mathbf{k}),\hat{a}_{s'}^\dagger(\mathbf{k}')]
 =(2\pi)^3\delta_{ss'}\delta^3(\mathbf{k}-\mathbf{k}').
 \label{eq:gravity_mode_commutator}
\end{align}
The incoming vacuum $\ket{0_g}$ is annihilated by $\hat{a}_s(\mathbf{k})$.

Alice's apparatus couples to this field through the matter action. To first order, the coupling is $S_{\mathrm{int}}=\frac{1}{2}\int\dd^4x\,h_{ij}^{\TT}T^{ij}$, which is linear in the field, so each oscillator is driven by a force that does not depend on the field itself. Taking $T^{\mu\nu}$ to be the total, conserved, classical source and neglecting gravitational backreaction on it, we show in Appendix~\ref{app:coherent} that the incoming vacuum evolves into
\begin{align}
 \ket{\alpha}&=\hat{D}[\alpha]\ket{0_g},\notag\\
 \hat{D}[\alpha]&\equiv\exp\!\left[\sum_s\intk
 \bigl(\alpha_s\hat{a}_s^\dagger-\alpha_s^*\hat{a}_s\bigr)\right],
 \label{eq:displacement}
\end{align}
where each amplitude and operator has the same momentum argument $\mathbf{k}$, and
\begin{align}
 \alpha_s(\mathbf{k})
 =\frac{i\kappa}{2\sqrt{2\omega_{\mathbf{k}}}}\,
 \varepsilon^{s*}_{ij}(\mathbf{k})\,
 \widetilde{T}^{ij}(\omega_{\mathbf{k}},\mathbf{k}).
\label{eq:alpha_source}
\end{align}
Here,
\begin{align}
 \widetilde{T}^{ij}(\omega,\mathbf{k}) \equiv \int\dd t\,\dd^3x\,
 e^{i(\omega t-\mathbf{k}\cdot\mathbf{x})}T^{ij}(t,\mathbf{x})
\end{align}
is the Fourier transform of the source. The displaced vacuum is a coherent state~\cite{Glauber1963,GerryKnight2005}, $\hat{a}_s(\mathbf{k})\ket{\alpha} =\alpha_s(\mathbf{k})\ket{\alpha}$; it is the quantum counterpart of the retarded classical calculation~\cite{LagaSuyama}. Alice's preparation is characterized by its amplitude profile $\alpha_s(\mathbf{k})$, with a mean number of gravitons
\begin{align}
 N_\alpha =\sum_s\intk|\alpha_s(\mathbf{k})|^2.
 \label{eq:coherent_number}
\end{align}

It is instructive to see what this state looks like for weak emission. We can collect the occupied profile into a single normalized wave packet, created by $\hat{a}_f^\dagger\equiv N_\alpha^{-1/2}\sum_s\intk\alpha_s\hat{a}_s^\dagger$. The state then becomes (Appendix~\ref{app:coherent})
\begin{align}\label{eq:weak_coherent_expansion}
    \ket{\alpha} =e^{-N_\alpha/2} \left[\ket{0_g}+\sqrt{N_\alpha}\ket{1_f} +\frac{N_\alpha}{\sqrt{2}}\ket{2_f}+\cdots\right],
\end{align}
a coherent superposition of the vacuum, a one-graviton packet, a two-graviton packet, and so on. A number measurement yields $n$ gravitons with the Poisson probability $e^{-N_\alpha}N_\alpha^n/n!$. The state, however, also carries information in the \emph{relative phases} between the occupation sectors. At weak emission, the coherence between the vacuum and the one-graviton packet,
\begin{align}
 \braket{0_g}{\alpha}\!\braket{\alpha}{1_f}=e^{-N_\alpha}\sqrt{N_\alpha},
\end{align}
is of order $\sqrt{N_\alpha}$, much larger than the probability of counting a single graviton, $N_\alpha$. This will be important shortly.

\subsection{Telling two records apart}
\label{sec:two_records}

Each of Alice's preparations thus leaves a coherent record in the radiation, and Eve wishes to tell such records apart. To quantify how different two records are, we look at their overlap. With the mode inner product and norm defined by
\begin{align}\label{eq:mode_inner_product}
 (\alpha,\beta) \equiv \sum_s\intk\alpha_s^*(\mathbf{k})\beta_s(\mathbf{k}),
 \quad \|\alpha\|^2 \equiv(\alpha,\alpha) = N_\alpha,
\end{align}
the overlap of two coherent states satisfies (Appendix~\ref{app:coherent})
\begin{align}\label{eq:coherent_overlap}
    |\!\braket{\alpha}{\beta}\!|^2 = \exp \left(-N_{\alpha-\beta}\right), \qquad N_{\alpha-\beta}\equiv\|\alpha-\beta\|^2.
\end{align}
The exponent depends not merely on the occupation numbers but also on how the two amplitudes \emph{interfere}; two records can carry the same energy and still be distinguished. The trace distance between two pure states is related to their overlap through
\begin{align}\label{eq:pure_trace_distance}
   D=\sqrt{1-|\!\braket{\alpha}{\beta}\!|^2},
\end{align}
so, by Eqs.~\eqref{eq:helstrom} and~\eqref{eq:coherent_overlap}, Eve's best probability of telling two equally likely records apart is
\begin{align}
 P_{\mathrm{guess}} =\frac{1}{2}\left(1+\sqrt{1-e^{-N_{\alpha-\beta}}}\right).
 \label{eq:pure_guess}
\end{align}
For $N_{\alpha-\beta}\ll1$, this is
\begin{align}
 P_{\mathrm{guess}} \simeq \frac{1}{2} +\frac{1}{2} \sqrt{N_{\alpha-\beta}},
\end{align}
so her advantage over a random guess is $\sqrt{N_{\alpha-\beta}}/2$, of the order of the amplitude rather than of the graviton number. (This is the vacuum--one-graviton coherence.) For a large separation, $N_{\alpha-\beta} \to \infty$, the records become perfectly distinguishable, $P_{\mathrm{guess}} \to 1$.

Because the map from source to amplitude is linear, $N_{\alpha-\beta}$ is simply the graviton number radiated by the \emph{difference} of the two sources. A waveform shared by two preparations cancels from the difference, however large it is; only the difference carries distinguishing information.

\subsection{Counting gravitons}
\label{sec:counting}

It remains to count the gravitons. Instead of using Eq.~\eqref{eq:alpha_source} directly, it is convenient to compute the number from the classical energy spectrum. Grouping the modes in Eq.~\eqref{eq:coherent_number} by frequency, we see that each graviton in the interval $\dd\omega$ carries energy $\omega$, so we need only divide the energy in each frequency interval by $\omega$,
\begin{align}
N_\alpha = \int_0^\infty
 \frac{\dd E_g}{\omega} = \int_0^\infty\frac{\dd\omega}{\omega}
 \frac{\dd E_g}{\dd\omega}.
 \label{eq:number_spectrum}
\end{align}
With the Fourier convention
\begin{align}
 \widetilde{I}_{ij}(\omega) \equiv\int\dd t\,e^{i\omega t}I_{ij}(t), \qquad
 I_{ij}(t) =\int\frac{\dd\omega}{2\pi}
 e^{-i\omega t}\widetilde{I}_{ij}(\omega),
\label{eq:temporal_fourier}
\end{align}
each time derivative brings down a factor of $-i\omega$, so the Fourier transform of $\dddot{I}_{ij}$ is $i\omega^3\widetilde{I}_{ij}$. Applying Parseval's theorem,
\begin{align}
    \int_{-\infty}^{\infty}\dd t\,|f(t)|^2 = \int_{-\infty}^{\infty}\frac{\dd\omega}{2\pi}|\widetilde{f}(\omega)|^2,
\end{align}
to Eq.~\eqref{eq:pulse_energy} then gives
\begin{align}
 E_g=\frac{G}{5}\int_{-\infty}^{\infty}\frac{\dd\omega}{2\pi}\,\omega^6\,
 {\widetilde{I}_{ij}^*} (\omega) {\widetilde{I}_{ij}}(\omega).
\end{align}
Since $I_{ij}(t)$ is real, $\widetilde{I}_{ij}(-\omega)=\widetilde{I}^*_{ij}(\omega)$, and the integrand is even in $\omega$. Folding the integral onto positive frequencies and using Eq.~\eqref{eq:number_spectrum}, we finally obtain\footnote{The same result follows directly from Eqs.~\eqref{eq:alpha_source} and~\eqref{eq:coherent_number}. In the long-wavelength limit, Eq.~\eqref{eq:gravity_stress_quadrupole} gives $\widetilde{T}^{ij}(\omega,\mathbf{k})\simeq\frac{1}{2}\widetilde{\ddot{M}}_{ij}(\omega)$, whose trace is removed by the polarization tensors. Summing $|\alpha_s|^2$ over polarizations with $\sum_s\varepsilon^s_{ij}\varepsilon^{s*}_{kl}=\Lambda_{ij,kl}(\mathbf{n})$, writing $\dd^3k=\omega^2\dd\omega\,\dd\Omega$, and doing the angular integral with Eq.~\eqref{eq:angular_TT} reproduces Eq.~\eqref{eq:quadrupole_number}.}
\begin{align}
 N_\alpha&=\frac{G}{5\pi}\int_0^\infty\dd\omega\,
 \omega^5\, {\widetilde{I}_{ij}^*} (\omega)\, {\widetilde{I}_{ij}}(\omega)\notag\\
 &=\frac{G}{5\pi}\int_0^\infty\dd\omega\,
 \omega\; \ddI_{ij}^{\,*}(\omega)\, \ddI_{ij}(\omega),
 \label{eq:quadrupole_number}
\end{align}
where $\ddI_{ij}(\omega)\equiv\int\dd t\,e^{i\omega t}\,\ddot{I}_{ij}(t)=-\omega^2\widetilde{I}_{ij}(\omega)$ is the Fourier transform of $\ddot{I}_{ij}$.

For the recoiling loop, Eq.~\eqref{eq:loop_quadrupole} gives $\ddI_{ij}$ in terms of the Fourier transform of $\dot{\mathbf{S}}$, and, since $\dot{\mathbf{S}}$ is perpendicular to $\evec{y}$, it follows that $\ddI^{\,*}_{ij}\ddI_{ij}=2\,|\widetilde{\dot{\mathbf{S}}}|^2$. The number of gravitons in the recoil waveform, which we call simply $N$, is therefore
\begin{align}
 N=\frac{2G}{5\pi}\int_0^\infty\dd\omega\,\omega\,\bigl|\widetilde{\dot{\mathbf{S}}}(\omega)\bigr|^2,
 \qquad
 \widetilde{\dot{\mathbf{S}}}(\omega)\equiv\int\dd t\,e^{i\omega t}\,\dot{\mathbf{S}}(t).
 \label{eq:spin_number}
\end{align}
At frequencies well below $1/\tg$, the exponential is nearly constant over the pulse, and $\widetilde{\dot{\mathbf{S}}}$ tends to $\Delta\mathbf{S}$, the net change in the angular momentum of the spin. It is nonzero because the loop is left tilting; this is the net change $\Delta\dot{I}^{\mathrm{loop}}_{ij}$ of Eq.~\eqref{eq:kick}. At frequencies well above $1/\tg$, the exponential oscillates many times during the pulse, and $\widetilde{\dot{\mathbf{S}}}$ dies off. The spectrum $|\widetilde{\dot{\mathbf{S}}}|^2$ is thus roughly flat up to a bandwidth $\omega_{\mathrm{b}}$ of order $1/\tg$, which we define through
\begin{align}
 \int_0^\infty\dd\omega\,\omega\,\bigl|\widetilde{\dot{\mathbf{S}}}(\omega)\bigr|^2
 \equiv\frac{1}{2}\,|\Delta\mathbf{S}|^2\,\omega_{\mathrm{b}}^2,
 \label{eq:bandwidth}
\end{align}
so that a spectrum exactly flat up to $\omega_{\mathrm{b}}$, and zero beyond, satisfies it identically. With this definition, and restoring $\hbar$ and $c$, Eq.~\eqref{eq:spin_number} becomes
\begin{align}
 N=\frac{1}{5\pi}\left(\frac{|\Delta\mathbf{S}|}{\hbar}\right)^{2}\bigl(\tP\,\omega_{\mathrm{b}}\bigr)^{2},
 \qquad \tP\equiv\sqrt{\frac{\hbar G}{c^5}},
 \label{eq:planck_number}
\end{align}
where $\tP$ is the Planck time.

To be definite, let Alice switch her field on and off with a smooth bump. Writing $\tau\equiv t/\tg$, we take
\begin{align}
 \dot{\theta}(t)=2m_0B(t)\propto\exp\!\left[-\frac{1}{\tau(1-\tau)}\right],\qquad 0<\tau<1,
 \label{eq:bump}
\end{align}
with $B=0$ otherwise, and with the constant of proportionality fixed by $\theta_\infty=\pi/2$. By Eq.~\eqref{eq:spin_mean}, $\dot{\mathbf{S}}$ is the time derivative of $\frac{1}{2}(-1)^x(\sin\theta,0,\cos\theta)$. Changing the integration variables in Eq.~\eqref{eq:spin_number} to $\tau$ and $\zeta\equiv\omega\tg$, and regarding $\theta$ as a function of $\tau$, we then find
\begin{align}
 N= C\left(\frac{\tP}{\tg}\right)^{2},
 \label{eq:N_bump}
\end{align}
with
\begin{align}
    C\equiv\frac{1}{10\pi}\int_0^\infty\dd\zeta\,\zeta\,\Bigg(&\left|\int_0^1\dd\tau\,e^{i\zeta\tau}\,(\sin\theta)'\right|^2\nonumber\\
    &+\left|\int_0^1\dd\tau\,e^{i\zeta\tau}\,(\cos\theta)'\right|^2\Bigg),
\end{align}
where a prime denotes $\dd/\dd\tau$. The number $C$ depends only on the shape of the pulse and on the final angle. A direct numerical evaluation for the bump of Eq.~\eqref{eq:bump} gives $C\approx2.3$ and $\omega_{\mathrm{b}}\approx 8.5/\tg$, consistent with Eq.~\eqref{eq:planck_number} for a $\pi/2$ rotation, for which $|\Delta\mathbf{S}|^2=\hbar^2/2$.

\subsection{Guessing the bit}
\label{sec:eve_bit}

We are now ready to answer Eve's question. Suppose Alice and Bob have announced that a given round was prepared in the $X$ basis. The radiation record of that round is a coherent state whose amplitude has two parts. One is radiated by everything that does not change with the bit, including what the loop does on its own; call it $\alpha_c$. It is the same for both bit values. The other is radiated by the recoil; call it $\alpha$ for $x=0$, so that it is $-\alpha$ for $x=1$, since the recoil flips with the bit. Its graviton number is the number we have just counted, $\|\alpha\|^2=N$. The two possible records are thus $\ket{\alpha_c+\alpha}$ and $\ket{\alpha_c-\alpha}$, which are separated by
\begin{align}
 \|(\alpha_c+\alpha)-(\alpha_c-\alpha)\|^2=4N.
\end{align}
The common amplitude $\alpha_c$, however large it is, has dropped out. By Eq.~\eqref{eq:pure_guess}, Eve's best probability of guessing the bit from the radiation alone is
\begin{align}
 P_{\mathrm{guess}}(x\mid a=X)
 =\frac{1}{2}\left(1+\sqrt{1-e^{-4N}}\right)\simeq\frac{1}{2}+\sqrt{N}.
 \label{eq:sign_bit_guess}
\end{align}
If the announced basis is $Z$, Alice applied no pulse, and the radiation tells Eve nothing about the bit.

\subsection{Mixed records and spin fluctuations}
\label{sec:mixed}

So far, records have been pure coherent states. Rarely, however, is Eve given a pure state. Before the bases are announced, she does not know the bit and must average over it, as in Eq.~\eqref{eq:conditional_states}. And the spin, whose moment we replaced by its mean in Sec.~\ref{sec:rotation}, is a quantum source whose fluctuations entangle the radiation with Alice's laboratory, so that Eve's record is mixed even when the basis and the bit are fixed. For weak records, however, neither kind of mixing is difficult to handle.

To first order in the amplitude, the weak record of Eq.~\eqref{eq:weak_coherent_expansion} is
\begin{align}
 \ket{\alpha} &= \ket{0_g}+\ket{v_\alpha}+ \mathcal{O}(\alpha^2),\nonumber\\
 \ket{v_\alpha}&\equiv\sum_s\intk\alpha_s(\mathbf{k})\,\hat{a}^\dagger_s(\mathbf{k})\ket{0_g}.
 \label{eq:first_order_record}
\end{align}
The state $\ket{v_\alpha}=\sqrt{N_\alpha}\ket{1_f}$ contains a single graviton. It is orthogonal to the vacuum, and $\braket{v_\alpha}{v_\beta}=(\alpha,\beta)$, so that its norm is $\|\alpha\| = \sqrt{N_\alpha}$. Most importantly, it is \emph{linear} in the waveform $\alpha$. Suppose, then, that Eve holds one of several weak records $\alpha_j$, the $j$th occurring with probability $p_j$, without knowing which. Her state is
\begin{align}
 \rho&=\sum_j p_j\ket{\alpha_j}\!\bra{\alpha_j}\notag\\
 &=\ket{0_g}\!\bra{0_g} +\ket{0_g}\!\bra{v_{\bar{\alpha}}} +\ket{v_{\bar{\alpha}}}\!\bra{0_g} +\mathcal{O}(\alpha^2),
\label{eq:mixture_first_order}
\end{align}
where, because $\ket{v_\alpha}$ is linear in $\alpha$, averaging it over $j$ merely replaces $\alpha_j$ by the \emph{average waveform}
\begin{align}
 \bar{\alpha}_s (\mathbf{k}) \equiv \sum_j p_j\, \alpha_{j,s} (\mathbf{k}).
\end{align}
To first order, then, a mixture of weak records cannot be distinguished from a pure record with the average waveform $\bar{\alpha}$.

Now take two such mixtures, $\rho_1$ and $\rho_2$, with average waveforms $\bar{\alpha}_1$ and $\bar{\alpha}_2$. By Eq.~\eqref{eq:mixture_first_order}, they differ at first order by
\begin{align}
 \rho_1 - \rho_2 = \ket{0_g}\!\bra{v_{\Delta\alpha}}+\ket{v_{\Delta\alpha}}\!\bra{0_g},\qquad \Delta\alpha\equiv\bar{\alpha}_1-\bar{\alpha}_2 .
\end{align}
Since $\ket{v_{\Delta\alpha}}$ is orthogonal to the vacuum, this operator acts only on the plane spanned by $\ket{0_g}$ and $\ket{v_{\Delta\alpha}}/\|\Delta\alpha\|$, where it is the matrix
\begin{align}
 \rho_1 - \rho_2 = \|\Delta\alpha\|\begin{pmatrix} 0 & 1\\ 1 & 0\end{pmatrix}.
\end{align}
Its eigenvalues are $\pm\|\Delta\alpha\|$, and hence its trace norm is $2\|\Delta\alpha\|$. By the triangle inequality, the second-order terms change the trace norm by at most their own trace norm, which is of the order of the graviton number, so
\begin{align}
 D =\|\bar{\alpha}_1-\bar{\alpha}_2\|+\mathcal{O}(N),
 \label{eq:mean_waveform_rule}
\end{align}
where $N$ here stands for the largest graviton number among the records involved. For two pure records, this is just the small-$N$ limit of Eq.~\eqref{eq:pure_trace_distance}. We call Eq.~\eqref{eq:mean_waveform_rule}, together with the argument behind it, the \emph{mean difference rule}.
If the average waveforms differ, Eve gains at the level of the amplitude, $\sqrt{N}$. If they coincide, she is reduced to counting gravitons, and her advantage drops to order $N$.

The fluctuations of the spin can be treated in the same way. In Appendix~\ref{app:quantum}, we keep the stress--energy of the laboratory as an operator, $\hat{T}^{ij}$, and show that, to first order in $\kappa$, tracing out the laboratory leaves the radiation in the state of Eq.~\eqref{eq:mixture_first_order}, with the average waveform sourced by the mean stress--energy $\avg{\hat{T}^{ij}}$. The mean difference rule therefore holds for any source, classical or quantum, with the average waveform understood as the mean field, averaged over both the quantum fluctuations and Eve's ignorance. In particular, the two records that Eve compares after the announcement differ at first order by $2\alpha$, so the leading term of Eq.~\eqref{eq:sign_bit_guess} holds for the actual spin, fluctuations and all. The fluctuations do add gravitons of their own, as many as the mean field emits (Appendix~\ref{app:spin_flip}), but these have no coherence with the vacuum, and they enter Eve's advantage only at order $N$.

\section{Active screening}\label{sec:screening}

Our discussion so far has focused on the case where Alice relies on passive screening. As noted in the introduction, one can also investigate an active screening approach, where the qubit itself is engineered to minimize gravitational leakage outside some local region. For a spin qubit, the classical analog would be hiding the spin of a central-core object from observers at infinity. We first describe the simplest pedagogical case, screening the angular momentum of a classical, slowly rotating body in the weak-gravity limit, and then turn to the quantum obstructions.

\subsection{A classical rotating body}

For a distant observer outside a slowly rotating body with angular momentum $J$, the metric is the Lense--Thirring metric. In spherical coordinates $(t,r,\vartheta,\varphi)$ centered on the body, the $t\varphi$ component of the metric picks up the frame-dragging term
\begin{align}
    g_{t\varphi}=-\frac{2GJ}{r}\sin^2 \vartheta,
\end{align}
which is clearly observable by Eve. The question then becomes whether one can screen this angular momentum. In terms of asymptotic fall-offs and metric components as functions of the angular momentum, the answer is trivially yes; one need only surround the spinning core with a counter-rotating shell of angular momentum $-J$. Inside the shell, the metric is then a combination of the Lense--Thirring and Brill--Cohen solutions~\cite{Brill:1966vsm}, while outside it the total angular momentum that sources frame dragging vanishes. In both regions, $g_{t\varphi}=-\omega(r)\,r^2\sin^2\vartheta$, where
\begin{align}
 \omega(r)=
 \begin{cases}
 \dfrac{2GJ}{r^3}-\dfrac{2GJ}{R_{\mathrm{shell}}^3}, & R_{\mathrm{core}}<r<R_{\mathrm{shell}},\\[1.5ex]
 0, & r>R_{\mathrm{shell}},
 \end{cases}
 \label{eq:brill_cohen}
\end{align}
where $\omega(r)$ is the angular velocity of the local inertial frames, $R_{\mathrm{core}}$ is the radius of the core, and $R_{\mathrm{shell}}$ is the radius of the shell. The angular momentum of the core is therefore invisible to Eve.

Both the core and the shell undergo centrifugal flattening, so each develops a quadrupole moment that, without further tuning, adds coherently. The exterior spacetime is then of the Hartle--Thorne type~\cite{Hartle:1968si}, with the far field
\begin{align}
   g_{tt} = -1 +\frac{2GM}{r} -\frac{2GQ\,P_2(\cos\vartheta)}{r^3},
\end{align}
where $M$ is the total mass, $Q$ is the total quadrupole moment of the core and the shell in the weak-gravity limit, and $P_2(\cos \vartheta)$ is the second Legendre polynomial. While a quadrupole does not select a direction, it does identify an axis, and hence reveals basis information usable by Eve. However, its field falls off as $1/r^3$, faster than the $1/r^2$ frame dragging of an unscreened $J$; Eve then receives less information, which makes eavesdropping more difficult. In principle, in the weak-gravity, slowly rotating case, this procedure could be extended order by order in the multipole moments by modifying the external mass distribution. This is consistent with the perspective of Ref.~\cite{DonnellyGiddings2017}, where quantum information can be screened to lowest order in $G$.

\subsection{A qubit at second order}
For a qubit, of course, not only must an individual spin be screenable, but so must its superpositions. Na\"{\i}vely, this still seems possible. Consider a pair of qubits. Both $\ket{\uparrow \downarrow}$ and $\ket{\downarrow \uparrow}$ have zero mean angular momentum, so the pair can encode a logical qubit whose mean angular momentum vanishes for any external observer. Fluctuations, however, still leak the $X$-basis bit.

To see this, let $\ket{\Phi}$ be a state of Alice's laboratory, and let $P_{\mathcal{C}}$ be the projector onto her code space $\mathcal{C}$. If we include the terms second order in $\kappa$ in Eq.~\eqref{eq:joint_first_order} and trace out the laboratory, then Eve's state $\rho_g[\Phi]$ can depend on $\ket{\Phi}$ only through two kinds of quantities. The first are the mean fields, $\bra{\Phi} \hat{\alpha}_s(\mathbf{k}) \ket{\Phi}$, at order $\kappa$. The second are the (time-ordered) second moments, $\langle\Phi|\hat{\alpha}^\dagger_s(\mathbf{k})\hat{\alpha}_{s'}(\mathbf{k}')|\Phi\rangle$ and $\langle\Phi|\hat{\alpha}_s(\mathbf{k})\hat{\alpha}_{s'}(\mathbf{k}')|\Phi\rangle$, which appear at order $\kappa^2$. These include the additional gravitons $\delta N_\alpha$ of Eq.~\eqref{eq:fluct_number}.

Complete screening requires $\rho_g[\Phi]$ to be identical for every $\ket{\Phi}$ in $\mathcal{C}$, so that Eve can tell nothing about the encoded state. At second order in $\kappa$, this implies that
\begin{align}
 P_{\mathcal{C}}\,\hat{\alpha}_s(\mathbf{k})\,P_{\mathcal{C}}&=\alpha_s(\mathbf{k})\,P_{\mathcal{C}},
 \label{eq:kl_mean}\\
 P_{\mathcal{C}}\,\hat{\alpha}^\dagger_s(\mathbf{k})\hat{\alpha}_{s'}(\mathbf{k}')\,P_{\mathcal{C}}&=c_{ss'}(\mathbf{k},\mathbf{k}')\,P_{\mathcal{C}},
 \label{eq:kl_populations}\\
 P_{\mathcal{C}}\,\hat{\alpha}_s(\mathbf{k})\hat{\alpha}_{s'}(\mathbf{k}')\,P_{\mathcal{C}}&=d_{ss'}(\mathbf{k},\mathbf{k}')\,P_{\mathcal{C}},
 \label{eq:kl_coherences}
\end{align}
where $c_{ss'}(\mathbf{k},\mathbf{k}')$ and $d_{ss'}(\mathbf{k},\mathbf{k}')$ are the second moments of the field amplitudes. These conditions are variations of the Knill--Laflamme conditions~\cite{KnillLaflamme1997} familiar from quantum error correction. For a static code, such as the one below, the same conditions hold with $\hat{\alpha}_s(\mathbf{k})$ replaced by the exterior multipole operators of $\hat{T}^{\mu\nu}$.

The classical screening above corresponds to satisfying the first condition on the mean field---the expectation value of gravitational waveforms is the same for any state in the code space. This again leaves a smaller residual effect, at second order. To see this, consider the simplest quantum extension of the classical screening above, a spin-$\tfrac{1}{2}$ central core surrounded by a spin-$\tfrac{1}{2}$ shell, with spherically symmetric radial profiles $\hat{\mathbf{s}}_{\mathrm{core}}(\mathbf{x})=f_{\mathrm{core}}(r)\,\hat{\mathbf{S}}_{\mathrm{core}}$ and $\hat{\mathbf{s}}_{\mathrm{shell}}(\mathbf{x})=f_{\mathrm{shell}}(r)\,\hat{\mathbf{S}}_{\mathrm{shell}}$, and with no spin--spin interaction. At lowest order in $\kappa$, the exterior metric and gravitational observables couple to the total spin $\hat{\mathbf{S}}=\hat{\mathbf{S}}_{\mathrm{core}}+\hat{\mathbf{S}}_{\mathrm{shell}}$. We now encode a qubit in these concentric spins, $\ket{0}=\ket{\uparrow \downarrow}$ and $\ket{1}=\ket{\downarrow \uparrow}$. Every encoded state, including superpositions, now has $\langle{\hat{\mathbf{S}}}\rangle=0$, so the mean field vanishes on the subspace, and we have screening at lowest order in $\kappa$. However, the bilinears $\hat{S}_a \hat{S}_b$ on the code space have the following structures,
\begin{align}
 P_{\mathcal{C}}\,\hat{\mathbf{S}}^2P_{\mathcal{C}}&=\id_{\mathcal{C}}+\sigma_x^{\mathcal{C}},
 \label{eq:code_S2}\\
 P_{\mathcal{C}}\,\hat{S}_z^2P_{\mathcal{C}}&=0,
 \label{eq:code_Sz2}\\
 P_{\mathcal{C}}\,\hat{S}_x^2P_{\mathcal{C}}=P_{\mathcal{C}}\,\hat{S}_y^2P_{\mathcal{C}}&=\tfrac{1}{2}\bigl(\id_{\mathcal{C}}+\sigma_x^{\mathcal{C}}\bigr),
 \label{eq:code_Sx2}
\end{align}
where $\id_{\mathcal{C}}$ and $\sigma_x^{\mathcal{C}}$ act on the encoded qubit in the code space. Hence, the second moments distinguish the $X$-basis states.

Eve cannot measure $\hat{\mathbf{S}}^2$ projectively. The field couples to $\hat{S}_a$ only weakly, so at best she can make a weak measurement whose statistics, at order $\kappa^2$, depend on the second moments $\langle\hat{S}_a \hat{S}_b \rangle$. If Alice encodes the qubit in the $Z$ basis, Eve learns nothing, because swapping the core with the shell commutes with $\hat{\mathbf{S}}$ while simultaneously exchanging $\ket{0}$ and $\ket{1}$. If, however, Alice encodes in the $X$ basis, the two states are the triplet state with $\hat{S}_z=0$ and the singlet, with $\avg{\hat{S}_x^2}=1$ and $0$, respectively. Eve's record therefore differs between the two bit values. Furthermore, Eve only measures fields that have already left Alice's region, so her measurement is invisible. Hence, as in the classical case, Eve has an undetectable advantage: there is an information leak that is second order in $\kappa$ even when the lowest-order mean field is completely screened. Again, one can try to screen out and modify codes to remove the successive leaks perturbatively, this time in powers of $\kappa$. The question is whether such screening works nonperturbatively.

\subsection{Beyond perturbation theory}
The above arguments are both perturbative. How screening works in nonperturbative gravity with full holography is an open question. For example, one can easily construct operators that still probe a central qubit even when its moments are screened by an external shell. A simple example is a boundary observer who chooses as a probe field an ingoing wave packet that penetrates through the outer shell, gets frame-dragged by the interior core in the Brill--Cohen region, and returns to the boundary. In principle, of course, this could be discovered by Alice, as she has control over her own region. Discovery aside, however, the information cannot be directly read off from the boundary metric in this situation. Instead, it must be decoded from the probe, which raises the question of the complexity of the information retrieval.

The perturbative screening mechanism of Ref.~\cite{DonnellyGiddings2017} holds for observables that are polynomial in the fields, order by order in $G$. In contrast, Raju and collaborators have argued that, since the Hamiltonian is a boundary term, if there is a unique vacuum $\ket{\Omega}$, the projector onto the vacuum, $\ket{\Omega}\!\bra{\Omega}=\lim_{\beta\to\infty}e^{-\beta H}$, belongs to the algebra of boundary observables. Hence, if a boundary observer has access to the complete algebra of operators in an arbitrarily short time band (near the past boundary of future null infinity, in flat space), they can reconstruct the entire Hilbert space~\cite{Laddha2021,Raju2021split,Raju2022}. Any bulk state must then be distinguishable from any other via boundary information only.

The two approaches differ simply in the algebras of observables that they consider. In the perturbative approach, the operators are polynomial in the fields, while the full holographic picture requires the vacuum projector, which is nonpolynomial. Resolving such nonpolynomial operators is conjectured to require exponential resources, i.e., the complexity of decoding the information grows. Information can be encoded nonlocally in the full picture~\cite{Geng2025} without requiring exponentially growing resources. In protocols where this is possible, however, there are obstructions to realizing both information localizability and perturbative holography. Overall, then, the fate of localization in the full holographic picture, and the trade-off in complexity and resources, remain unresolved.

\section{Conclusion}
\label{sec:conclusion}

We have calculated how much information gravity leaks about a bit carried by a Poincar\'e charge, here a spin, when Alice relies on passive screening, and the advantage that this leak gives Eve in the BB84 protocol. For the simple toy model of a spin rotated by a current loop, the answer is Eq.~\eqref{eq:N_bump}. The radiation that depends on the bit contains about $(\tP/\tg)^2$ gravitons, and Eve guesses the bit with an advantage of about $\tP/\tg$. Only the duration of the pulse sets this scale. The radius, mass, and current of the loop all drop out, and the shape of the pulse enters only through the overall prefactor $C$. Other mechanisms for rotating a spin qubit certainly differ in their details, but we expect the scaling to remain the same, with only the prefactor changing, perhaps significantly. The advantage is extremely small, but it illustrates a point of principle. Every electromagnetic trace of the same preparation---the dipole field of the spin, the field of the loop, and whatever both radiate---can be removed by surrounding the apparatus with a (super)conductor, without knowing anything about the apparatus. Nothing comparable exists for the gravitational counterpart.

We also showed how systems that actively screen the mean Poincar\'e charges can have much lower leakage order by order in the relevant expansions, depending on whether the corresponding code satisfies the Knill--Laflamme conditions. Such screening, however, does not rule out probes of Alice's encoded state by Eve, although these may be discoverable, and exact screening likely fails in full holographic quantum gravity. Whether Eve can usefully recover the information in polynomial time, however, remains an open question.

\section*{AI Use Disclosure}
The authors used Claude Opus 5.5 and GPT-6.2 Astra to discuss aspects of the physical results, to check derivations and proofs, and to polish the manuscript. The authors directed this use, independently checked all AI-assisted suggestions, and take full responsibility for the content of this paper.

\appendix
\renewcommand*{\thesubsection}{\thesection.\arabic{subsection}}
\renewcommand*{\thesubsubsection}{\thesubsection.\arabic{subsubsection}}

\section{Coherent states from a classical source}
\label{app:coherent}

In this appendix, we derive the field operator of Eq.~\eqref{eq:gravity_mode_expansion}, the coherent state of Eq.~\eqref{eq:displacement}, and the overlap of Eq.~\eqref{eq:coherent_overlap}. We follow the standard canonical construction~\cite{TongQFT}. We first identify the oscillators of the free field, then work out how a classical source drives a single representative oscillator, and finally sum over all oscillators to assemble the field.

\subsection{Perturbations as harmonic oscillators}
\label{app:oscillators}

The Einstein--Hilbert action, whose variation gives the geometric part of Eq.~\eqref{EinsteinFieldEquations}, is
\begin{align}
    S_{\mathrm{EH}} = \frac{1}{16 \pi G} \int \dd^4 x \sqrt{-g} R,
\end{align}
where $g \equiv \det g_{\mu\nu}$ is the metric determinant and $R$ is the Ricci scalar. Writing $g_{\mu\nu} = \eta_{\mu\nu} +h_{\mu\nu}$, expanding the Einstein--Hilbert action to quadratic order in $h_{\mu\nu}$, and keeping only its free TT sector gives
\begin{align}
 S_{\mathrm{rad}}=\frac{1}{64\pi G}\int\dd^4x\,
 \left[\dot{h}_{ij}^{\TT}\dot{h}_{ij}^{\TT}
 -\partial_kh_{ij}^{\TT}\partial_kh_{ij}^{\TT}\right].
 \label{eq:gravity_free_action}
\end{align}
With $\kappa\equiv \sqrt{32\pi G}$ and $\gamma_{ij} \equiv h_{ij}^{\TT}/\kappa$, the action takes the canonical form
\begin{align}
 S_{\mathrm{rad}}=\frac{1}{2}\int\dd^4x\,
 \left[\dot{\gamma}_{ij}\dot{\gamma}_{ij}
 -(\partial_k\gamma_{ij})(\partial_k\gamma_{ij})\right].
 \label{eq:gravity_canonical_action}
\end{align}
To see the oscillator content of this action, we put the field in a large box, so that the allowed wave vectors are discrete, and expand
\begin{align}
 \gamma_{ij}(t,\mathbf{x})=\sum_{s,\mathbf{k}} q_{s,\mathbf{k}}(t)\,\Psi^{s,\mathbf{k}}_{ij}(\mathbf{x})
\end{align}
in orthonormal real TT spatial modes, $\Psi^{s,\mathbf{k}}_{ij}(\mathbf{x})$, labeled by a polarization $s$ and a wave vector $\mathbf{k}$, and satisfying
\begin{align}
 -\nabla^2\Psi^{s,\mathbf{k}}_{ij}=\omega_{\mathbf{k}}^2\Psi^{s,\mathbf{k}}_{ij}.
\end{align}
Orthonormality removes the cross terms between different modes, so that
\begin{align}
 \int\dd^3x\,\dot{\gamma}_{ij}\dot{\gamma}_{ij}=\sum_{s,\mathbf{k}}\dot{q}_{s,\mathbf{k}}^2,
\end{align}
and integrating the gradient term by parts gives
\begin{align}
 \int\dd^3x\,(\partial_k\gamma_{ij})(\partial_k\gamma_{ij})
 =-\int\dd^3x\,\gamma_{ij}\nabla^2\gamma_{ij} =\sum_{s,\mathbf{k}}\omega_{\mathbf{k}}^2q_{s,\mathbf{k}}^2.
\end{align}
Each independent amplitude $q_{s,\mathbf{k}}(t)$ then contributes the action
\begin{align}
 S_{s,\mathbf{k}} = \int \dd t \, L_{s,\mathbf{k}} =\frac{1}{2}\int\dd t\,
 (\dot{q}_{s,\mathbf{k}}^2-\omega_{\mathbf{k}}^2 q_{s,\mathbf{k}}^2),
 \label{eq:gravity_oscillator_action}
\end{align}
with $\omega_{\mathbf{k}}=|\mathbf{k}|$.
Thus, the free radiation field is nothing but a collection of independent harmonic oscillators.

As usual, we trade velocities for canonical momenta,
\begin{align}
 p_{s,\mathbf{k}} \equiv \frac{\partial L_{s,\mathbf{k}}}{\partial\dot{q}_{s,\mathbf{k}}}= \dot{q}_{s,\mathbf{k}}.
\end{align}
The Hamiltonian is then obtained by a Legendre transform,
\begin{align}
    H_{s,\mathbf{k}} \equiv p_{s,\mathbf{k}} \dot{q}_{s,\mathbf{k}} - L_{s,\mathbf{k}} =\frac{1}{2}\left(p_{s,\mathbf{k}}^2 +\omega_{\mathbf{k}}^2 q_{s,\mathbf{k}}^2\right).
\end{align}
To pass to the quantum theory, we promote $q_{s,\mathbf{k}}$ and $p_{s,\mathbf{k}}$ to operators and impose the canonical commutation relation $[\hat{q}_{s,\mathbf{k}},\hat{p}_{s,\mathbf{k}}]=i$. (We now drop the subscripts to lighten the notation.) Defining the time-independent ladder operators $\hat{a}$ and $\hat{a}^\dagger$ through
\begin{align}
 \hat{q} \equiv \frac{\hat{a}+\hat{a}^\dagger}{\sqrt{2\omega}},\qquad
 \hat{p} \equiv -i\sqrt{\frac{\omega}{2}}(\hat{a}-\hat{a}^\dagger),
\end{align}
we find that $[\hat{q},\hat{p}]=i$ is equivalent to $[\hat{a},\hat{a}^\dagger]=1$. Moreover,
\begin{align}
 \hat{H} =\frac{1}{2}(\hat{p}^2+\omega^2\hat{q}^2)
 =\omega\left(\hat{a}^\dagger\hat{a}+\frac{1}{2}\right).
\label{eq:gravity_free_oscillator_hamiltonian}
\end{align}
These are Schr\"odinger-picture operators, in the sense that they have no explicit time dependence; the state is what carries the time evolution of the system.

\subsection{A classically driven oscillator}
\label{app:driven}

In the presence of a real, classical source $J(t)$, the Lagrangian of each mode contains an additional interaction term,
\begin{align}
    L_{s,\mathbf{k}} =\frac{1}{2} \left(\dot{q}_{s,\mathbf{k}}^2-\omega_{\mathbf{k}}^2 q_{s,\mathbf{k}}^2\right) +Jq_{s,\mathbf{k}}.
\end{align}
Because the interaction term does not depend on $\dot{q}_{s,\mathbf{k}}$, the canonical momentum is still $p_{s,\mathbf{k}} =\dot{q}_{s,\mathbf{k}}$, and a Legendre transform gives the Hamiltonian
\begin{align}
    H_{s,\mathbf{k}} =\frac{1}{2} \left(p_{s,\mathbf{k}}^2+\omega_{\mathbf{k}}^2 q_{s,\mathbf{k}}^2\right) -J q_{s,\mathbf{k}}.
\end{align}
On quantization, and again dropping the subscripts, this becomes
\begin{align}
\hat{H}(t)=\hat{H}_0+\hat{H}_{\mathrm{int}}(t),
\end{align}
with
\begin{align}
    \hat{H}_0 \equiv \omega\left(\hat{a}^\dagger\hat{a}+\frac{1}{2}\right), \qquad \hat{H}_{\mathrm{int}}(t)=-J(t)\hat{q}. \label{eq:gravity_driven_hamiltonian}
\end{align}

It is convenient to keep the free evolution separate from the interaction, since only the latter carries information about Alice's preparation. For this reason, we work in the interaction picture. Taking the reference time to be zero, we define
\begin{align}
 \ket{\psi_I(t)}& \equiv e^{i\hat{H}_0t}\ket{\psi(t)},\label{eq:gravity_interaction_picture_state}\\
 \hat{O}_I(t)& \equiv e^{i\hat{H}_0t}\hat{O} e^{-i\hat{H}_0t}.
\label{eq:gravity_interaction_picture_operator}
\end{align}
Differentiating Eq.~\eqref{eq:gravity_interaction_picture_state} and using the Schr\"odinger equation,
\begin{align}
 i\partial_t\ket{\psi(t)} = \hat{H} \ket{\psi(t)},
\end{align}
we find that the free-Hamiltonian terms cancel, and we are left with
\begin{align}
i\partial_t\ket{\psi_I(t)}=\hat{H}_I(t)\ket{\psi_I(t)},
\label{eq:gravity_interaction_state}
\end{align}
where
\begin{align}
 \hat{H}_I(t) \equiv e^{i\hat{H}_0t}\hat{H}_{\mathrm{int}}(t)e^{-i\hat{H}_0t}
 =-J(t)\hat{q}_I(t).
\label{eq:gravity_interaction_hamiltonian}
\end{align}
To evaluate conjugations of this kind, we use the Hadamard lemma~\cite{GerryKnight2005},
\begin{align}
 e^{\hat{X}}\hat{Y} e^{-\hat{X}}
 =\hat{Y}+[\hat{X},\hat{Y}] +\frac{1}{2!}[\hat{X},[\hat{X},\hat{Y}]]+\cdots,
\label{eq:hadamard_lemma}
\end{align}
which expresses a conjugated operator as a series of nested commutators. Setting $\hat{X}=i\hat{H}_0t$ and $\hat{Y}=\hat{a}$, and using the commutator $[\hat{H}_0,\hat{a}]=-\omega\hat{a}$, we find $[\hat{X},\hat{Y}]=-i\omega t\,\hat{a}$. Every nested commutator thus brings another factor of $-i\omega t$, and the series sums to
\begin{align}
 \hat{a}_I(t)=\sum_{n=0}^{\infty}\frac{(-i\omega t)^n}{n!}\,\hat{a}=\hat{a}\, e^{-i\omega t}.
\end{align}
It follows that
\begin{align}
 \hat{q}_I(t)=\frac{\hat{a} e^{-i\omega t}
 +\hat{a}^\dagger e^{i\omega t}}{\sqrt{2\omega}}.
 \label{eq:gravity_one_oscillator}
\end{align}
This is the same result we would have obtained had there been no interaction, which confirms that, in the interaction picture, operators evolve with the free Hamiltonian. The response to the source shows up in the state, to which we now turn.

Let the state evolve as
\begin{align}
    \ket{\psi_I(t)}=\hat{U}_I(t,t_i)\ket{\psi_I(t_i)}.
\end{align}
Substituting this into Eq.~\eqref{eq:gravity_interaction_state} gives a differential equation for the evolution operator itself,
\begin{align}
    i\partial_{t}\hat{U}_I(t,t_i)=\hat{H}_I(t)\hat{U}_I(t,t_i),
\end{align}
with $\hat{U}_I(t_i,t_i)=\id$. The formal solution is
\begin{align}
 \hat{U}_I(t,t_i)=\mathcal{T}\exp\!\left[-i\int_{t_i}^{t}
 \dd t'\,\hat{H}_I(t')\right],
 \label{eq:gravity_time_ordered_evolution}
\end{align}
where $\mathcal{T}$ is the time-ordering operator, which places later-time operators to the left. Ignoring time ordering for the moment and using Eqs.~\eqref{eq:gravity_interaction_hamiltonian} and~\eqref{eq:gravity_one_oscillator}, we find
\begin{align}
 -i\int_{t_i}^{t}\dd t'\,\hat{H}_I(t')
 &=\frac{i}{\sqrt{2\omega}}\int_{t_i}^{t}\dd t'\,J(t')\left(\hat{a} e^{-i\omega t'}+\hat{a}^\dagger e^{i\omega t'}\right)\nonumber\\
 &=\alpha\hat{a}^\dagger-\alpha^*\hat{a},
 \label{eq:driven_oscillator}
\end{align}
where
\begin{align}
 \alpha&\equiv\frac{i}{\sqrt{2\omega}}\int_{t_i}^{t}
 \dd t'\,J(t')e^{i\omega t'}.
 \label{alpha-coeff}
\end{align}
To restore the time ordering, notice that
\begin{align}
 [\hat{q}_I(t),\hat{q}_I(t')]
 &=\frac{1}{2\omega}\left(e^{-i\omega(t-t')}-e^{i\omega(t-t')}\right)\nonumber\\
 &=-\frac{i}{\omega}\sin[\omega(t-t')]\,\id,
\end{align}
so that
\begin{align}
 [-i\hat{H}_I(t),-i\hat{H}_I(t')]
 &=-J(t)J(t')[\hat{q}_I(t),\hat{q}_I(t')]\nonumber\\
 &=\frac{iJ(t)J(t')}{\omega}\sin[\omega(t-t')]\,\id.
\end{align}
This is a c-number times the identity, so every further nested commutator with it vanishes. We can therefore combine the short-time factors with the Baker--Campbell--Hausdorff (BCH) identity~\cite{GerryKnight2005} in its terminating form,
\begin{align}
 e^{\hat{X}+\hat{Y}} = e^{\hat{X}}e^{\hat{Y}} e^{-\frac{1}{2}[\hat{X},\hat{Y}]} ,
 \label{eq:bch_central}
\end{align}
which holds whenever $[\hat{X}, [\hat{X},\hat{Y}]]=[\hat{Y}, [\hat{X},\hat{Y}]]=0$. Each commutator contribution is purely imaginary and proportional to the identity, so repeated use of this formula gives the same result as with no time ordering, up to an overall phase $e^{i\chi}$. Thus,
\begin{align}
 \hat{U}_I=e^{i\chi}\hat{D}(\alpha),\qquad
 \hat{D}(\alpha) \equiv e^{\alpha\hat{a}^\dagger-\alpha^*\hat{a}}.
\label{eq:oscillator_displacement_evolution}
\end{align}

For a specified classical source, an incoming vacuum $\ket{0_g}$ therefore evolves into the displaced vacuum $e^{i\chi}\hat{D}(\alpha)\ket{0_g}$. The identity $[\hat{a},\hat{D}(\alpha)]=\alpha\hat{D}(\alpha)$, which follows from the Hadamard lemma, then gives the coherent-state eigenvalue equation
\begin{align}
    \hat{a} \ket{\alpha} = \alpha \ket{\alpha}, \qquad \ket{\alpha} \equiv \hat{D}(\alpha) \ket{0_g}.
\end{align}
A classically driven oscillator that starts in its ground state thus ends in a coherent state. Everything that follows is this single-mode result applied mode by mode.

\subsection{From one oscillator to the field}
\label{app:field}

The field operator generalizes Eq.~\eqref{eq:gravity_one_oscillator} to all the modes. Combining the real standing waves of each wave vector into traveling waves and letting the box volume tend to infinity, so that sums over $\mathbf{k}$ become integrals $\intk$, we arrive at the interaction-picture field operator of Eq.~\eqref{eq:gravity_mode_expansion}.\footnote{We suppress the interaction-picture subscript $I$ on the field for simplicity, but it is to be understood that the time dependence of the field always refers to free propagation.} Its polarization tensors have unit norm and span the TT tensors transverse to $\mathbf{n}\equiv\mathbf{k}/|\mathbf{k}|$,
\begin{align}
\varepsilon^{s*}_{ij}\varepsilon^{s'}_{ij}=\delta_{ss'},\qquad
   \sum_s \varepsilon^s_{ij}\varepsilon^{s*}_{kl}=\Lambda_{ij,kl}(\mathbf{n}),
\end{align}
the commutator of Eq.~\eqref{eq:gravity_mode_commutator} carries the factor $(2\pi)^3$ of the continuum normalization, and the incoming vacuum is defined by
\begin{align}
    \hat{a}_s(\mathbf{k})\ket{0_g} \equiv 0.
\end{align}

Next, we take $T^{\mu\nu}$ to be the total, conserved, classical source, neglect gravitational backreaction on it, and assume that its radiating part admits incoming and outgoing free modes. The coupling to the source follows from variation of the matter action,
\begin{align}
 \delta S_m=\frac{1}{2}\int\dd^4x\,T^{\mu\nu}\delta g_{\mu\nu},
\end{align}
whose TT part at first order is
\begin{align}
 S_{\mathrm{int}}=\frac{1}{2}\int\dd^4x\,h_{ij}^{\TT}T^{ij}.
\end{align}
Since this term contains no field velocity, the interaction Hamiltonian is simply minus the interaction Lagrangian,
\begin{align}
 \hat{H}_I(t)=-\frac{1}{2}\int\dd^3x\,
 \hat{h}_{ij}^{\TT}(t,\mathbf{x})T^{ij}(t,\mathbf{x}).
 \label{eq:interaction}
\end{align}
It is linear in the field, so each independent mode is driven in exactly the same way as the single oscillator above, and time ordering again costs no more than an overall phase. Inserting Eq.~\eqref{eq:gravity_mode_expansion} into Eq.~\eqref{eq:interaction}, we find
\begin{align}
 -i\int\dd t\,\hat{H}_I =\sum_s\intk\left(\alpha_s\hat{a}_s^\dagger-\alpha_s^*\hat{a}_s\right),
\end{align}
where each amplitude and operator has the same momentum argument $\mathbf{k}$, and the coefficient of $\hat{a}_s^\dagger(\mathbf{k})$ is the amplitude $\alpha_s(\mathbf{k})$ of Eq.~\eqref{eq:alpha_source}, the field version of Eq.~\eqref{alpha-coeff}. If the incoming radiation is in $\ket{0_g}$, the outgoing radiation is therefore in the displaced vacuum of Eq.~\eqref{eq:displacement}, which is again a coherent state,
\begin{align}\label{eq:coherent_eigenstate}
 \hat{a}_s(\mathbf{k})\ket{\alpha} =\alpha_s(\mathbf{k})\ket{\alpha}.
\end{align}

With the vacuum energy subtracted, the number operator and the free radiation Hamiltonian are
\begin{align}
 \hat{N}_g&=\sum_s\intk\hat{a}_s^\dagger(\mathbf{k}) \hat{a}_s(\mathbf{k}) ,\\
 \hat{H}_g&=\sum_s\intk\omega_{\mathbf{k}}\hat{a}_s^\dagger (\mathbf{k}) \hat{a}_s(\mathbf{k}).
\label{eq:gravity_number_energy_operators}
\end{align}
Using Eq.~\eqref{eq:coherent_eigenstate}, we obtain the mean number of Eq.~\eqref{eq:coherent_number} and the mean energy,
\begin{align}
 E_\alpha\equiv \bra{\alpha} \hat{H}_g \ket{\alpha} =\sum_s\intk\omega_{\mathbf{k}}|\alpha_s(\mathbf{k})|^2.
 \label{eq:coherent_number_energy}
\end{align}

For $N_\alpha>0$, it is convenient to collect the occupied profile into a single normalized mode,
\begin{align}
 f_s(\mathbf{k})\equiv\frac{\alpha_s(\mathbf{k})}{\sqrt{N_\alpha}},
\end{align}
and define the corresponding wave-packet operator
\begin{align}
 \hat{a}_f^\dagger &\equiv \sum_s\intk f_s(\mathbf{k})\,\hat{a}_s^\dagger(\mathbf{k}) \notag\\
 &= \frac{1}{\sqrt{N_\alpha}}\sum_s\intk\alpha_s(\mathbf{k})\hat{a}_s^\dagger(\mathbf{k}),\qquad
 [\hat{a}_f,\hat{a}_f^\dagger]=1,
\label{eq:gravity_one_graviton_packet}
\end{align}
where the commutator follows from Eq.~\eqref{eq:gravity_mode_commutator}. Equation~\eqref{eq:displacement} then becomes
\begin{align}
\hat{D}[\alpha] =\exp\!\left[\sqrt{N_\alpha}\,(\hat{a}_f^\dagger-\hat{a}_f)\right],
\end{align}
and the whole multimode displacement now acts on a single mode. Applying the BCH identity of Eq.~\eqref{eq:bch_central} with $\hat{X}=\sqrt{N_\alpha}\,\hat{a}_f^\dagger$ and $\hat{Y}=-\sqrt{N_\alpha}\,\hat{a}_f$, for which $[\hat{X},\hat{Y}]=N_\alpha$, we find
\begin{align}
 \hat{D}[\alpha]=e^{-N_\alpha/2} \exp\left(\sqrt{N_\alpha}\,\hat{a}_f^\dagger\right) \exp\left(-\sqrt{N_\alpha}\,\hat{a}_f \right).
\end{align}
Acting on the vacuum, the last exponential gives $1$, and expanding the middle exponential gives
\begin{align}\label{eq:weak_coherent_compact}
 \ket{\alpha} =e^{-N_\alpha/2}
 \sum_{n=0}^\infty\frac{N_\alpha^{n/2}}{\sqrt{n!}}\ket{n_f}, \qquad \ket{n_f} \equiv \frac{(\hat{a}_f^\dagger)^n}{\sqrt{n!}}\ket{0_g},
\end{align}
which is Eq.~\eqref{eq:weak_coherent_expansion} of the main text. A number measurement yields the outcome $n$ with probability
\begin{align}
    \Pr(n\mid \alpha) \equiv |\!\braket{n_f}{\alpha}\!|^2 =e^{-N_\alpha}\frac{N_\alpha^n}{n!},
\end{align}
which is a Poisson distribution.

\subsection{The overlap of two coherent states}
\label{app:overlap}

Finally, we derive the overlap of Eq.~\eqref{eq:coherent_overlap}. With the mode inner product of Eq.~\eqref{eq:mode_inner_product}, we introduce the shorthand
\begin{align}
 \hat{A}_\alpha \equiv \sqrt{N_\alpha}\, \hat{a}_f = \sum_s\intk\alpha^*_s (\mathbf{k})\, \hat{a}_s (\mathbf{k}).
\end{align}
By Eqs.~\eqref{eq:gravity_one_graviton_packet} and~\eqref{eq:weak_coherent_compact},
\begin{align}\label{eq:coherent_vacuum_form}
 \ket{\alpha}=e^{-N_\alpha/2}e^{\hat{A}_\alpha^\dagger}\ket{0_g},
\end{align}
and hence
\begin{align}\label{eq:overlap_vacuum_form}
    \braket{\alpha}{\beta} = e^{-\frac{1}{2}(N_\alpha +N_\beta)} \bra{0_g} e^{\hat{A}_\alpha} e^{\hat{A}^\dagger_\beta} \ket{0_g}.
\end{align}
By Eq.~\eqref{eq:gravity_mode_commutator}, the commutator of the two shorthand operators is
\begin{align}
    [\hat{A}_\alpha,\hat{A}_\beta^\dagger] &= \sum_{s, s'} \intkk \alpha^*_s (\mathbf{k}) \beta_{s'} (\mathbf{k}') [\hat{a}_s(\mathbf{k}),\hat{a}_{s'}^\dagger(\mathbf{k}')] \notag \\
    &= \sum_s \intk \alpha^*_s (\mathbf{k}) \beta_{s} (\mathbf{k})
    =(\alpha,\beta),
\end{align}
which is just a c-number. The BCH identity, Eq.~\eqref{eq:bch_central}, then allows us to swap the two exponentials in Eq.~\eqref{eq:overlap_vacuum_form},
\begin{align}
    e^{\hat{A}_\alpha}e^{\hat{A}_\beta^\dagger} = e^{\hat{A}_\beta^\dagger}e^{\hat{A}_\alpha}e^{(\alpha,\beta)}.
\end{align}
Since $\hat{A}_\alpha \ket{0_g} =0$, the swapped exponentials act trivially on the vacuum, $e^{\hat{A}_\alpha} \ket{0_g} =\ket{0_g}$ and $\bra{0_g}e^{\hat{A}_\beta^\dagger}=\bra{0_g}$, and Eq.~\eqref{eq:overlap_vacuum_form} reduces to
\begin{align}\label{eq:coherent_overlap_amplitude}
\braket{\alpha}{\beta} =\exp\left[-\frac{1}{2}\left(N_\alpha + N_\beta\right) +(\alpha,\beta)\right].
\end{align}
Taking the modulus squared gives
\begin{align}
|\!\braket{\alpha}{\beta}\!|^2 = \exp\left[-N_\alpha-N_\beta+2\Real\,(\alpha,\beta) \right],
\end{align}
and, noticing that $N_\alpha+N_\beta-2\Real\,(\alpha,\beta)=\|\alpha-\beta\|^2$, we recover Eq.~\eqref{eq:coherent_overlap}.

\section{The spin as a quantum source}
\label{app:quantum}

In the main text, we replaced the moment of the spin by its mean, as if the source of the radiation were classical. Here we keep the source quantum. We show that, to first order in $\kappa$, the radiation that Eve holds depends only on the mean stress--energy, which is the statement used in Sec.~\ref{sec:mixed}, and we find what the fluctuations of the spin add.

\subsection{The radiation to first order in \texorpdfstring{$\kappa$}{kappa}}
\label{app:quantum_source}

The total stress--energy of the spin and the apparatus that controls it is fundamentally a quantum-mechanical operator, and, for a single spin, its fluctuations are not small. To see what they change, let $\hat{T}^{ij}(t,\mathbf{x})$ be an operator on the Hilbert space of Alice's laboratory, with its time dependence generated by the laboratory's own dynamics, and let $\ket{\Phi}$ be the state of the laboratory before any graviton is emitted. The steps that led to Eq.~\eqref{eq:alpha_source} go through as before, except that the sources at different times no longer commute, and the time-ordered exponential can no longer be summed in closed form. To first order in $\kappa$, however, no ordering is needed, and the joint state after the emission is
\begin{align}
 \ket{\Phi}\ket{0_g}
 +\sum_s\intk\hat{a}_s^\dagger(\mathbf{k})\,\hat{\alpha}_s(\mathbf{k})\ket{\Phi}\ket{0_g}
 +\mathcal{O}(\kappa^2),
 \label{eq:joint_first_order}
\end{align}
where
\begin{align}
 \hat{\alpha}_s(\mathbf{k})\equiv\frac{i\kappa}{2\sqrt{2\omega_{\mathbf{k}}}}\,
 \varepsilon^{s*}_{ij}(\mathbf{k})\int\dd t\,\dd^3x\,
 e^{i(\omega_{\mathbf{k}} t-\mathbf{k}\cdot\mathbf{x})}\,\hat{T}^{ij}(t,\mathbf{x}).
 \label{eq:alpha_operator}
\end{align}
This is just Eq.~\eqref{eq:alpha_source} with the operator source in place of the classical one. Each emitted graviton leaves its imprint on the laboratory through $\hat{\alpha}_s(\mathbf{k})$, so the radiation and the laboratory are in general entangled. Eve, however, holds only the radiation, and tracing out the laboratory gives
\begin{align}
 \rho_g=\ket{0_g}\!\bra{0_g}+\ket{v_\alpha}\!\bra{0_g}+\ket{0_g}\!\bra{v_\alpha}+\mathcal{O}(\kappa^2),
 \label{eq:reduced_first_order}
\end{align}
with $\ket{v_\alpha}$ as in Eq.~\eqref{eq:first_order_record} and
\begin{align}
 \alpha_s(\mathbf{k})\equiv\bra{\Phi}\hat{\alpha}_s(\mathbf{k})\ket{\Phi} .
\end{align}
To first order, Eve's state thus has the form of Eq.~\eqref{eq:mixture_first_order}, with the waveform sourced by the expectation value $\avg{\hat{T}^{ij}}$; the fluctuations of the source do not enter at this order. They do, however, enter at the next order, in the populations. Writing $\hat{\alpha}_s=\alpha_s+\delta\hat{\alpha}_s$, the mean number of emitted gravitons is
\begin{align}
 N_{\mathrm{tot}}&=\sum_s\intk\bra{\Phi}\hat{\alpha}_s^\dagger(\mathbf{k})\hat{\alpha}_s(\mathbf{k})\ket{\Phi}
 =N_\alpha +\delta N_\alpha,
\label{eq:fluct_number}
\end{align}
where
\begin{align}
 \delta N_\alpha \equiv\sum_s\intk\bra{\Phi}\delta\hat{\alpha}_s^\dagger(\mathbf{k})\,\delta\hat{\alpha}_s(\mathbf{k})\ket{\Phi}\ \ge0 .
\end{align}
These additional gravitons are entangled with the laboratory and carry no coherence with the vacuum. Results of order $N$, which count gravitons, are therefore sensitive to the fluctuations; for these, a classical source gives the right scaling but not, in general, the right coefficient.
\\
\subsection{Spin-flip gravitons}
\label{app:spin_flip}

For the spin and the loop, the fluctuations can be found explicitly. The force on the loop, and with it Eq.~\eqref{eq:loop_quadrupole}, is linear in the moment of the spin, so the operator behind the recoil is the angular momentum of the spin in the Heisenberg picture,
\begin{align}
 \hat{\mathbf{S}}(t)=\frac{1}{2}\,\hat{U}^\dagger(t)\,\boldsymbol{\sigma}\,\hat{U}(t),
\end{align}
with $\hat{U}(t)$ from Eq.~\eqref{eq:spin_evolution}. Its component along $\evec{y}$ is left unchanged by the rotation and does not radiate. Its components in the plane of the rotation follow from
\begin{align}
 \hat{U}^\dagger\sigma_x\hat{U}&=\sigma_x\cos\theta+\sigma_z\sin\theta,\\
 \hat{U}^\dagger\sigma_z\hat{U}&=\sigma_z\cos\theta-\sigma_x\sin\theta.
\end{align}
Let these act on the initial state $\ket{0}$; the state $\ket{1}$ works the same way. The terms in $\sigma_z$ return $\ket{0}$, with the profile $\frac{1}{2}(\sin\theta,0,\cos\theta)$. That is the mean angular momentum of Eq.~\eqref{eq:spin_mean}, and it gives the gravitons that we have already counted. The terms in $\sigma_x$ return $\ket{1}$, with the profile $\frac{1}{2}(\cos\theta,0,-\sin\theta)$, which is the mean angular momentum with $\theta$ advanced by $\pi/2$. These give the additional gravitons $\delta N$ of Eq.~\eqref{eq:fluct_number}. Because they come with the spin in the state orthogonal to the one Alice intends, we call them spin-flip gravitons. The two profiles have the same components, up to a swap and a sign, so their spectra in Eq.~\eqref{eq:spin_number} coincide, and $\delta N=N$. There are as many spin-flip gravitons as gravitons of the mean field, and the recoil emits $2N$ gravitons in all. The spin-flip gravitons carry no mean field, however, and they change Eve's advantage only at order $N$.

\bibliographystyle{apsrev4-2}
\bibliography{mainrefs}
\end{document}